\documentclass[11pt,a4paper]{article}

\usepackage[utf8]{inputenc}
\usepackage[T1]{fontenc}
\usepackage[margin=2.6cm]{geometry}
\usepackage{amsmath,amssymb,amsthm,mathtools}
\usepackage{booktabs}
\usepackage{xcolor}
\usepackage{enumitem}
\usepackage{tikz}
\usetikzlibrary{decorations.pathreplacing,patterns}
\usepackage[ruled,vlined,linesnumbered]{algorithm2e}
\usepackage[colorlinks=true,linkcolor=blue!50!black,citecolor=green!40!black,urlcolor=blue!50!black]{hyperref}
\usepackage[capitalise,nameinlink]{cleveref}
\usepackage{authblk}

\newtheorem{theorem}{Theorem}[section]
\newtheorem{lemma}[theorem]{Lemma}
\newtheorem{proposition}[theorem]{Proposition}
\newtheorem{corollary}[theorem]{Corollary}

\theoremstyle{definition}
\newtheorem{definition}[theorem]{Definition}
\newtheorem{assumption}[theorem]{Assumption}
\newtheorem{problem}[theorem]{Problem}
\theoremstyle{remark}
\newtheorem{remark}[theorem]{Remark}
\newtheorem{example}[theorem]{Example}

\newcommand{\F}{\mathbb{F}}
\newcommand{\Fq}{\mathbb{F}_q}
\newcommand{\Fqm}{\mathbb{F}_{q^m}}
\newcommand{\cM}{\mathcal{M}}
\newcommand{\SA}{\mathbb{A}}
\newcommand{\SB}{\mathbb{B}}
\newcommand{\cC}{\mathcal{C}}
\newcommand{\cF}{\mathcal{F}}
\newcommand{\Supp}{\mathrm{Supp}}
\newcommand{\SuppK}{\mathrm{Supp}_K}
\newcommand{\SuppL}{\mathrm{Supp}_L}
\newcommand{\rk}{\mathrm{rk}}
\newcommand{\Mat}{\mathrm{Mat}}
\newcommand{\Gr}{\mathrm{Gr}}
\newcommand{\Adv}{\mathrm{Adv}}
\newcommand{\Span}{\mathrm{span}}
\newcommand{\sk}{\mathsf{sk}}
\newcommand{\pk}{\mathsf{pk}}
\newcommand{\ct}{\mathsf{ct}}
\newcommand{\KeyGen}{\mathsf{KeyGen}}
\newcommand{\Enc}{\mathsf{Enc}}
\newcommand{\Dec}{\mathsf{Dec}}
\newcommand{\Eval}{\mathsf{Eval}}
\newcommand{\SubDec}{\mathsf{SubDec}}
\newcommand{\BEnc}{\mathsf{BEnc}}
\newcommand{\Sim}{\mathsf{Sim}}
\newcommand{\cA}{\mathcal{A}}
\newcommand{\cB}{\mathcal{B}}
\newcommand{\DIBRD}{\mathsf{DIBRD}}
\newcommand{\DIRSD}{\mathsf{DIRSD}}
\newcommand{\DIRSL}{\mathsf{DIRSL}}
\newcommand{\binomq}[2]{\genfrac{[}{]}{0pt}{}{#1}{#2}_q}

\title{Secret-Key and Public-Key SHE with Unlimited Ciphertexts\\ from Random Ideal Rank Metric Codes}
\author[1]{Victor Dyseryn}
\author[2]{Philippe Gaborit}
\affil[1]{LTCI, Télécom Paris, IP Paris, Palaiseau, France}
\affil[2]{XLIM, Université de Limoges, France}
\date{Preliminary draft --- \today}

\begin{document}
\maketitle

\begin{abstract}
The secret-key somewhat homomorphic encryption (SHE) scheme of Aguilar Melchor, Dyseryn and Gaborit (DCC 2025) evaluates low-degree polynomials on ciphertexts built from random ideal codes in the rank metric. Its decryption is a fixed linear map, so all noise vectors share a support chosen at key generation: the scheme falls under Brakerski's barrier for linear decryption, and only a handful of ciphertexts can be published under one key. We remove this limitation by encrypting every message with a fresh noise support and recovering the support at decryption time. Plaintexts are taken in the tensor product of two subspaces of the two fields that make up the ciphertext ring; in suitable bases they occupy a block of a matrix whose other blocks only contain noise, and the message is recovered by a Schur complement computation inspired by erasure decoding, without any knowledge of the support. Arbitrary subspaces let the payload fill almost the whole ciphertext for affine circuits, and subfields provide a packing that is compatible with multiplication. We prove explicit decryption-failure bounds for degree-two circuits and show that the secret-key scheme is IND-CPA for any polynomial number of ciphertexts under a decisional ideal blockwise rank decoding assumption. The same decoder turns the RQC public-key encryption scheme into a public-key SHE by changing only the message encoding. A key made of several syndromes sharing one support gives several plaintext slots per ciphertext, whose joint decoding needs less redundancy, and a sender may reuse one support for a small batch of ciphertexts, which reduces the noise; both rely on rank support learning assumptions. Without any re-randomization, the public-key scheme is perfectly circuit-private, in a simulation-based form of Gentry's definition, for affine circuits and for all polynomials of bidegree $(1,1)$ in two batches of inputs, a setting from which the trivial scheme is excluded. We analyse the best known attacks and give parameters at the 128-bit security level with a decryption failure probability below $2^{-128}$.
\end{abstract}

%\tableofcontents
%\newpage

% ==================================================================
\section{Introduction}\label{sec:intro}
% ==================================================================

\subsection{Context}

Homomorphic encryption allows a server to compute on encrypted data. Since Gentry's breakthrough~\cite{Gen09}, all practical schemes rely on lattice assumptions: BGV~\cite{BGV12}, BFV~\cite{Bra12,FV12}, CKKS~\cite{CKKS17} and their variants. For post-quantum public-key encryption, signatures and key exchange, the community has found it valuable to diversify assumptions; the same motivation applies to homomorphic encryption, but very few candidates exist outside lattices.

Code-based homomorphic encryption runs into a structural obstacle identified by Brakerski~\cite{Bra13}: if decryption is an \emph{exact linear function} of the ciphertext, then a homomorphic scheme leaks its key to an adversary who sees enough ciphertexts, because homomorphic operations let her generate many linear equations on the decryption key. We refer to this as the \emph{Brakerski barrier}. The scheme of Aguilar Melchor, Dyseryn and Gaborit~\cite{ADG25} (ADG), the first practical code-based somewhat homomorphic encryption (SHE) scheme, is based on random ideal codes in the rank metric and decrypts with a fixed linear projection; it therefore falls under the barrier, and its parameters allow only nine ciphertexts per key at degree two. To our knowledge, ADG is the only practical non-lattice post-quantum scheme evaluating degree-two polynomials, and no practical code-based public-key SHE was known.

\subsection{Contributions}

\paragraph{Secret key: fresh supports and subspace message recovery.} We remove the limit on the number of ciphertexts per key of ADG by encrypting each message with its own random noise support $E\subset\Fqm$ of dimension $r$, with a secret key uniform in the ring. Decryption is then no longer a fixed linear projection, which takes the scheme out of the scope of the Brakerski barrier, and the scheme supports an unlimited (polynomial) number of ciphertexts per key. The price is that the decryptor does not know the support of the noise. To decode without it, we introduce a new technique, \emph{subspace message recovery} (\cref{sec:subdec}), inspired by the \emph{simple codes} of Gaborit, Hauteville, Phan and Tillich~\cite{GHPT17}, whose parity-check matrix makes some coordinates of the error appear in the clear, so that they reveal its support. Writing the ciphertext ring as $R=\Fqm\otimes\F_{q^n}$, we take the plaintext space $\cM=\SA\otimes\SB$ for subspaces $\SA\subseteq\Fqm$ and $\SB\subseteq\F_{q^n}$ of dimensions $a$ and $b$. In adapted bases, a decrypted value $y=\mu+e$ is an $m\times n$ matrix in which $\mu$ only occupies the top-left $a\times b$ block, while the noise $e$ has rank $D\ll m,n$ and is seen in the clear on the rows outside $\SA$ and on the columns outside $\SB$: it is a simple code in two dimensions, decoded by the Schur complement
\[
\mu_{11} = y_{11} - y_{12}\, y_{22}^{-}\, y_{21}.
\]
We prove that this is correct if and only if the noise support meets $\SA$ and its dual support meets $\SB$ trivially, and we derive explicit failure bounds for every degree-two circuit, without any heuristic on the distribution of the noise (\cref{thm:subdec-fresh,thm:structured}). For affine circuits, $\SA$ and $\SB$ can be almost the whole of $\Fqm$ and $\F_{q^n}$, so that the payload fills almost the whole ciphertext; for products, subfields give a packing compatible with multiplication. Security reduces tightly to the \emph{decisional ideal blockwise rank decoding} problem $\DIBRD$ (first row of \cref{tab:intro-assumptions}, \cref{sec:sk}): $\tau$ ciphertexts form a decoding instance made of $\tau$ blocks with independent supports of rank $r$, whose best known attacks are the dedicated attacks of~\cite{ABDGV24}, which do not improve with the number of ciphertexts beyond three (\cref{sec:attacks}).

\paragraph{Public key: RQC with a subspace message encoding.} We obtain a public-key SHE with an unlimited number of ciphertexts by adapting the RQC encryption scheme~\cite{RQC18} to the subspace message encoding (\cref{sec:pk}). The key, the encryption randomness and the ciphertext format are those of RQC, but the message is placed in $\cM$ instead of a Gabidulin codeword, so that products of ciphertexts decrypt to products of messages, and Gabidulin decoding is replaced by subspace message recovery. With one key syndrome, security relies on the decisional ideal rank syndrome decoding assumptions $\DIRSD_2^{(1)}$ for the key and $\DIRSD_3$ for the ciphertexts. We then batch messages in two ways, at the cost of replacing these assumptions by decisional ideal rank support learning ($\DIRSL$) assumptions (rows 3 and 5 of \cref{tab:intro-assumptions}). A key made of $k$ syndromes sharing one support, as in the multiple-syndrome variants of RQC~\cite{BBBG24}, gives $k$ plaintext slots per ciphertext, whose joint decoding divides by $k$ the redundancy needed on one side of the decoder, and the key relies on $\DIRSL^{(1)}_2$ with $k\le w-1$; and a sender may reuse one support for a batch of $\ell\le r-1$ ciphertexts, which reduces the noise of additions and products inside the batch, the ciphertexts relying on $\DIRSL_{k+2}$ with $\ell$ samples.

\paragraph{Circuit privacy.} When the decryptor must learn the result of the computation and nothing else, the trivial scheme, which forwards the circuit and its input ciphertexts, is excluded. We prove that the public-key scheme is perfectly circuit-private, in a simulation-based form of Gentry's definition, for every public key and against a distinguisher holding the secret key (\cref{sec:privacy}). This holds for affine circuits of any number of batches, with the scheme unchanged, and, with an encoding of the inputs padded with known coordinates, for all polynomials $x^TAx'+\alpha^Tx+\beta^Tx'+\gamma$ of two batches, which include products and inner products. The proof uses the fact that the randomness of a batch lives in an $L$-vector space on which $GL_\ell(L)$ acts without changing the decrypted value: the evaluated ciphertexts are simulated as they are, without re-randomization or noise flooding.

\medskip
Finally, we review the attacks on these assumptions, including the effect of the ideal structure and of the subfields (\cref{sec:attacks}), and we compute parameters at the 128-bit security level with a decryption failure probability below $2^{-128}$, using the CryptographicEstimators library for rank decoding and our own scripts for blockwise decoding and RSL (\cref{sec:params}). For a payload of at least 32 bits, a fresh ciphertext takes 5.9~kB in the secret-key scheme and 7.8~kB in the public-key scheme for four additions, and 7.5~kB and 144.5~kB for one product (\cref{tab:intro-sizes}). Since our schemes are not compact, we use these parameters to compare them directly with the trivial scheme (\cref{sec:trivial}).

\begin{table}[h]
\centering\small
\begin{tabular}{@{}lll@{}}
\toprule
Scheme & Assumption & Search problem\\
\midrule
SK, $\tau$ ciphertexts & $\DIBRD(q,m,n,r,\tau)$ & blockwise RD, $\tau$ blocks of length $n$ and rank $r$\\
PK, key, $k=1$ & $\DIRSD^{(1)}_2(q,m,n,w)$ & RSD $[2n,n]$, weight $w$\\
PK, key, $2\le k\le w-1$ & $\DIRSL^{(1)}_2(q,m,n,w,k)$ & RSL $[2n,n]$, weight $w$, $kn$ syndromes\\
PK, ciphertext, $\ell=1$ & $\DIRSD_{k+2}(q,m,n,r)$ & RSD $[(k+2)n,n]$, weight $r$\\
PK, batch of $\ell\le r-1$ & $\DIRSL_{k+2}(q,m,n,r,\ell)$ & RSL $[(k+2)n,n]$, weight $r$, $\ell n$ syndromes\\
\bottomrule
\end{tabular}
\caption{Assumptions of the two schemes, with $k$ key syndromes and batches of $\ell$ ciphertexts in the public-key scheme (\cref{sec:problems,tab:assumption-map}).}
\label{tab:intro-assumptions}
\end{table}

\subsection{Related work}

\paragraph{Codes in the Hamming metric.} Early attempts~\cite{BL11,AAPS11} used structured codes. The public-key scheme of Bogdanov and Lee~\cite{BL11} was broken by Brakerski~\cite{Bra13}, whose attack motivated the barrier recalled above. The secret-key schemes of Armknecht, Augot, Perret and Sadeghi~\cite{AAPS11} need evaluation codes and support only a bounded number of ciphertexts.

\paragraph{Codes in the rank metric.} In ADG~\cite{ADG25}, the secret key is a low-rank vector $s$ with support $F\subset\Fqm$ of dimension $w$, a ciphertext is $(u, v = su + e + g\,\mu)$ with $e$ supported by $F$, and decryption applies a fixed $\Fq$-linear form that vanishes on the noise space and on its products. Additions are free, products are possible up to any constant degree, with parameters given up to degree five, and the degree-two ciphertexts are below one kilobyte. Since decryption is a fixed linear projection, it must vanish on every honest noise, so all noise vectors live in the same space $F$ (and its products), fixed at key generation. The attack of~\cite[Prop.~8]{ADG25} materializes the Brakerski barrier: $\tau$ ciphertexts form a single ideal rank decoding instance of growing length but \emph{constant} rank $w$, which is solved by linearization as soon as $\tau\ge 2w$. The proposed parameters therefore allow only about $3w/4$ ciphertexts per key: nine at degree two, three at degree five. Our constructions also build on rank-metric public-key encryption: the RQC scheme~\cite{RQC18} and its multiple-syndrome variants~\cite{BBBG24}, the Rank Support Learning problem and the simple codes introduced for the rank-based IBE of~\cite{GHPT17}, and the blockwise rank decoding problem of~\cite{ABDGV24}, also known as the ideal Learning with Rank Errors problem~\cite{BBCGH18}.

\paragraph{Other approaches.} Corrigan-Gibbs, Henzinger, Kalai and Vaikuntanathan~\cite{CHKV25} (CHKV) obtain a secret-key SHE for polynomials of degree $O(\log\lambda/\log\log\lambda)$ from sparse LPN, combined with a linearly homomorphic encryption (LHE) scheme that they instantiate from DDH or DCR, which are not post-quantum. The secure aggregation scheme of~\cite{BELW26} from codes is only additive.

\paragraph{Comparison.} \Cref{tab:intro-sizes} compares the schemes; a more detailed comparison is given in \cref{tab:comparison}. ADG has the smallest ciphertexts, below one kilobyte, but for a payload of 20 bits and at most nine ciphertexts per key; its parameters grow with the number of independent ciphertexts. Our secret-key scheme removes this limit for about 6 to 8~kB per ciphertext with at least 32 bits of payload, and its payload grows with the parameters, up to almost the whole ciphertext for affine circuits. Our public-key scheme is, to our knowledge, the first code-based public-key SHE; its products are more expensive than in the secret-key scheme, because the noise of a fresh ciphertext has rank $wr$ instead of $r$. Both code-based schemes evaluate polynomials of any constant degree, with parameters growing exponentially in the degree, whereas CHKV reaches a degree $O(\log\lambda/\log\log\lambda)$ but relies on a non-post-quantum LHE and gives no concrete parameters.

\begin{table}[h]
\centering\footnotesize
\setlength{\tabcolsep}{3pt}
\begin{tabular}{@{}lccccc@{}}
\toprule
& PQ & Degree & 4 additions & one product & $2^{20}$-bit payloads\\
& & & $\ge32$ bits & $\ge32$ bits (evaluated) & affine / product\\
\midrule
This work, SK & \checkmark & $O(1)$ & 5.9~kB & 7.5~kB (11.3~kB) & 0.38 / 0.028\\
This work, PK & \checkmark & $O(1)$ & 7.8~kB ($k=5$, $\ell=4$) & 144.5~kB (216.8~kB) & 0.41 / 0.0058\\
ADG~\cite{ADG25}, SK & \checkmark & $O(1)$ & -- & 0.9~kB$^\dagger$ & -- / --\\
CHKV~\cite{CHKV25}, SK & $\times$ & $O(\frac{\log\lambda}{\log\log\lambda})$ & -- & -- & --\\
\bottomrule
\end{tabular}
\caption{Fresh ciphertext sizes at the 128-bit level (decryption failure below $2^{-128}$ for our schemes), and ratio of the payload to the fresh ciphertext for a payload of $2^{20}$ bits (with limits $1/2$ and $1/36$ for the secret-key scheme, $k/(k+1)$ and $k/(2(k+1)(2wr+3))$ for the public-key scheme with $k$ slots); ``PQ'': post-quantum, CHKV relying on DDH or DCR (\cref{tab:sk-params,tab:pk-params,tab:large,tab:comparison}); ``4 additions'' is the class $\cF^+_4$ ($\cF^+_{4,4}$ for PK, with $k=5$ key syndromes) and ``one product'' is $\cF^\times$ ($\cF^\times_{\mathrm{cross}}$ for PK), see \cref{sec:sk-correctness}. Degree $O(1)$: any constant degree $d$, with parameters growing like $r^d$ for our secret-key scheme, $(wr)^d$ for our public-key scheme (\cref{rem:higher-degree,rem:pk-higher-degree}) and $w^d$ for ADG; our parameters are for degree two, and ADG gives parameters up to degree five. $^\dagger$Parameters of ADG for a payload of 20 bits only, allowing at most 9 ciphertexts per key; for a larger number of ciphertexts, the parameters of ADG grow with the number of independent ciphertexts. Large-payload ratios are not computed for ADG.}
\label{tab:intro-sizes}
\end{table}

\subsection{Technical overview}

\paragraph{Notation.} Let $K=\Fqm$, let $P\in\Fq[X]$ be irreducible of degree $n$ with $\gcd(m,n)=1$, $L = \Fq[X]/(P)\simeq\F_{q^n}$ and $R = K[X]/(P)$. Because $\gcd(m,n)=1$, $P$ remains irreducible over $K$ and $R\simeq K\otimes_{\Fq}L\simeq \F_{q^{mn}}$ is a field. An element $y\in R$ is a vector of $n$ coefficients in $K$; its rank weight is the dimension of the $\Fq$-span of its coefficients, its \emph{support} $\SuppK(y)\subseteq K$. Since $P$ has coefficients in $\Fq$, products in $R$ multiply supports: $\SuppK(xy)\subseteq\SuppK(x)\SuppK(y)$. This is the property that makes ideal rank metric codes homomorphic.

\paragraph{From ADG to fresh supports.} A secret-key ciphertext is $c = (u, v = su + \mu + e)$ where $s,u\in R$ are uniform and $e$ has its coefficients in a fresh random subspace $E\subset K$ of dimension $r$. As usual, $c$ is read as the polynomial $c(Z) = v - uZ\in R[Z]$, so that $c(s) = \mu + e$; sums and products of ciphertexts are sums and products in $R[Z]$, and $c_f(s) = f(\mu_1+e_1,\dots,\mu_N+e_N) = f(\mu) + Z_f$ for every polynomial $f$. For one product, $Z_f = \mu_1 e_2 + \mu_2 e_1 + e_1e_2$ has its support in $\F_{q^a}E_1 + \F_{q^a}E_2 + E_1E_2$, of dimension at most $r^2+2ar$. Since $s$ is uniform, one ciphertext is perfectly hiding; two ciphertexts give, after elimination of $s$, a $[2n,n]$ ideal code and an error made of two blocks of rank $r$ with \emph{independent} supports. This is the blockwise rank decoding problem of~\cite{ABDGV24}, also known as the (ideal) Learning with Rank Errors problem~\cite{BBCGH18}.

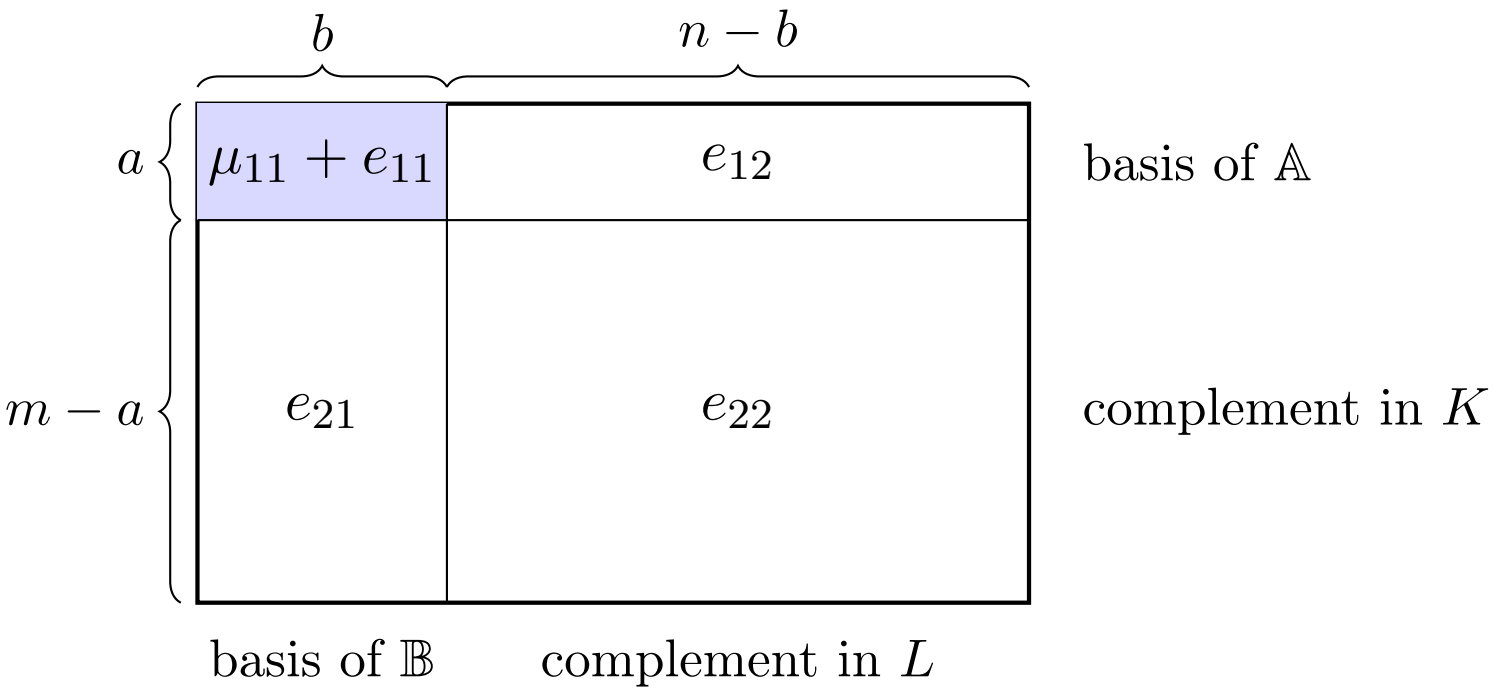
\begin{figure}[t]
\centering
\begin{tikzpicture}[scale=0.55]
\draw[thick] (0,0) rectangle (10,6);
\fill[blue!15] (0,4.6) rectangle (3,6);
\draw (0,4.6) -- (10,4.6);
\draw (3,0) -- (3,6);
\node at (1.5,5.3) {$\mu_{11}+e_{11}$};
\node at (6.5,5.3) {$e_{12}$};
\node at (1.5,2.3) {$e_{21}$};
\node at (6.5,2.3) {$e_{22}$};
\draw[decorate,decoration={brace,amplitude=4pt}] (0,6.2) -- (3,6.2) node[midway,above=3pt] {\small $b$};
\draw[decorate,decoration={brace,amplitude=4pt}] (3,6.2) -- (10,6.2) node[midway,above=3pt] {\small $n-b$};
\draw[decorate,decoration={brace,amplitude=4pt,mirror}] (-0.2,6) -- (-0.2,4.6) node[midway,left=3pt] {\small $a$};
\draw[decorate,decoration={brace,amplitude=4pt,mirror}] (-0.2,4.6) -- (-0.2,0) node[midway,left=3pt] {\small $m-a$};
\node[right] at (10.4,5.3) {\small basis of $\SA$};
\node[right] at (10.4,2.3) {\small complement in $K$};
\node[below] at (1.5,-0.2) {\small basis of $\SB$};
\node[below] at (6.5,-0.2) {\small complement in $L$};
\end{tikzpicture}
\caption{Decrypted value $y=\mu+e$ in adapted bases. The message lives in the shaded $a\times b$ block; the noise $e$ has rank $D\ll\min(m-a,n-b)$, and the known blocks $e_{12},e_{21},e_{22}$ determine $e_{11}$.}
\label{fig:blocks}
\end{figure}

\paragraph{Decoding without the support.} After evaluation, the decryptor holds $y = \mu + e$ with $\mu\in\cM=\SA\otimes\SB$ and $e$ of rank $D$, but does not know $\SuppK(e)$. Choose an $\Fq$-basis of $K$ starting with a basis of $\SA$ and an $\Fq$-basis of $L$ starting with a basis of $\SB$; for the polynomial subspaces $\SA=\Span(1,\dots,Z^{a-1})$ and $\SB=\Span(1,\dots,X^{b-1})$, these are the monomial bases. In these bases, $y$ becomes an $m\times n$ matrix over $\Fq$ and
\[
y =
\begin{pmatrix} y_{11} & y_{12}\\ y_{21} & y_{22}\end{pmatrix}
=
\begin{pmatrix} \mu_{11} & 0\\ 0 & 0\end{pmatrix}
+
\begin{pmatrix} e_{11} & e_{12}\\ e_{21} & e_{22}\end{pmatrix},
\qquad \rk(e) = D,
\]
with $y_{11}$ of size $a\times b$ (\cref{fig:blocks}). Three blocks of the rank-$D$ matrix $e$ are known exactly; recovering $\mu$ amounts to completing the missing block $e_{11}$, as in erasure decoding. This is a two-dimensional version of the decoding of simple codes~\cite{GHPT17}: the clear columns reveal the support of the noise, and the clear rows give a linear system for the noise in the top-left block (\cref{sec:simple}). When $\rk(e_{22}) = \rk(e)$, the completion is unique and given by $e_{11} = e_{12}e_{22}^- e_{21}$ for any generalized inverse. The condition $\rk(e_{22})=\rk(e)$ splits into two geometric conditions: the column space of $e$ (its support in $K$) meets $\SA$ trivially, and its row space (its ``dual support'' in $L$) meets $\SB$ trivially. Both conditions are also necessary. Nothing here uses a multiplicative structure of $\SA$ and $\SB$: subspaces suffice for affine circuits, and subfields, which make $\cM$ a field, are needed only for products.

\paragraph{Public key: RQC with a new message encoding.} Our public-key scheme is the RQC encryption scheme~\cite{RQC18}, with a single modification: the message encoding. In RQC, the public key is $(h,s=x+hy)$ with $x,y$ of rank $w$, a ciphertext is $(u,v)=(r_1+hr_2,\ \mu G+sr_2+e)$ with $r_1,r_2,e$ of rank $r$, and decryption decodes $v-uy=\mu G+(xr_2-r_1y+e)$ in a Gabidulin code. The codewords $\mu G$ are not stable under multiplication. We instead place the message in $\cM$, i.e.\ $v=sr_2+e+\mu$: products of ciphertexts then decrypt to products of messages (with subfields), and Gabidulin decoding is replaced by the subspace decoder, applied to a noise whose support lies in $FE$, of dimension at most $wr$ for a fresh ciphertext. The key, the encryption randomness and the ciphertext format are those of RQC. The security of a ciphertext with known message is the decisional ideal rank syndrome decoding problem for a $[3n,n]$ ideal code.

\paragraph{Multiple syndromes.} Following the multiple-syndrome variants of RQC~\cite{BBBG24}, the key may be a tuple $(h,s_1,\dots,s_k)$ with $s_j=x_j+hy_j$ and all $x_j,y_j$ supported by the same $F$. A ciphertext is $(u,v_1,\dots,v_k)$ with $v_j=s_jr_2+e_j+\mu_j$: one $u$ for $k$ slots. The noises $x_jr_2-r_1y_j+e_j$ of the slots share their support $FE$, while their parts in $L$ are independent. Stacking the $k$ slots gives an $m\times kn$ matrix of rank at most $wr$: the decoder needs the same redundancy as before on the $K$ side, but only $k(n-b)$ instead of $n-b$ larger than the noise dimension on the $L$ side. The key becomes an ideal RSL instance with $kn$ syndromes, which forces $k\le w-1$, and the ciphertext code becomes $[(k+2)n,n]$.

\paragraph{Batches.} If $\ell$ ciphertexts share one support $E$, they are $\ell$ syndromes of the same ideal code with errors of the same support, i.e.\ an ideal RSL instance with $\ell$ samples. Through the ideal shifts $X^j$, each sample provides $n$ syndromes, so the instance has $\ell n$ syndromes in the usual RSL terminology, and the polynomial attack of Debris-Alazard and Tillich~\cite{DT18} forces $\ell\le r-1$.

\subsection{Organization}
\Cref{sec:prelim} recalls rank metric codes, ideal codes, the hardness assumptions and the security notions. \Cref{sec:subdec} presents the subspace message recovery. \Cref{sec:sk,sec:pk} present the secret-key and public-key schemes, their homomorphic operations, correctness and security. \Cref{sec:trivial} compares the schemes with the trivial scheme, and \cref{sec:privacy} studies circuit privacy, a setting where the trivial scheme is excluded. \Cref{sec:attacks} analyses the best known attacks and \cref{sec:params} gives parameters and comparisons.

% ==================================================================
\section{Preliminaries}\label{sec:prelim}
% ==================================================================

\subsection{Linear algebra}

Throughout, $q$ is a prime power and all dimensions are over $\Fq$ unless stated otherwise. For $\Fq$-subspaces $V,W$ of a field, $VW$ denotes the $\Fq$-span of the products $vw$, $v\in V$, $w\in W$. Then $\dim VW\le \dim V\dim W$ and $\dim V^2\le\binom{\dim V+1}{2}$. For $0\le r\le m$ we write $\Gr_r(K)$ for the set of $r$-dimensional $\Fq$-subspaces of $K=\Fqm$, whose cardinality is the Gaussian binomial $\binomq{m}{r}$, and
\[
\rho_r(m,q) = \prod_{j=0}^{r-1}\left(1 - q^{j-m}\right)
\]
for the probability that $r$ uniform elements of $\Fqm$ are linearly independent.

\begin{lemma}\label{lem:random-subspaces}
Let $V\subseteq\Fq^{N}$ be a fixed subspace of dimension $c$.
\begin{enumerate}[label=(\roman*)]
\item If $E\in\Gr_r(\Fq^N)$ is uniform, then $\Pr[E\cap V=\{0\}] = \prod_{i=0}^{r-1}\frac{q^N - q^{c+i}}{q^N - q^i}\ \ge\ 1 - \frac{(q^c-1)(q^r-1)}{(q-1)(q^N-1)}$.
\item If $w_1,\dots,w_r\in\Fq^N$ are independent and uniform, then the probability that their images in $\Fq^N/V$ are linearly independent is $\prod_{i=0}^{r-1}(1-q^{i-(N-c)}) \ge 1 - \frac{q^{r}-1}{(q-1)q^{N-c}}$.
\item If $E_1,\dots,E_F\in\Gr_r(\Fq^N)$ are independent and uniform, then $\Pr[E_1+\dots+E_F\ne\Fq^N]\le q^{N-rF}/(q-1)$.
\end{enumerate}
\end{lemma}
\begin{proof}
(i) The number of $r$-dimensional subspaces meeting $V$ trivially is $q^{cr}\binomq{N-c}{r}$; dividing by $\binomq{N}{r}$ gives the product. For the bound, each of the $(q^c-1)/(q-1)$ lines of $V$ lies in $E$ with probability $(q^r-1)/(q^N-1)$. (ii) The images are independent uniform vectors of a space of dimension $N-c$; the $i$-th one avoids the span of the previous ones with probability $1-q^{i-(N-c)}$. (iii) The sum is proper if and only if it lies in one of the $(q^N-1)/(q-1)$ hyperplanes $H$, and $\Pr[E_i\subseteq H]=(q^{N-r}-1)/(q^N-1)\le q^{-r}$ independently for each $i$.
\end{proof}

A \emph{generalized inverse} of a matrix $M$ is a matrix $M^-$ with $MM^-M = M$. One can be computed by extracting an invertible $\rk(M)\times\rk(M)$ submatrix. We use the following form of the Schur complement rank formula.

\begin{lemma}[Schur complement]\label{lem:schur}
Let $Y = \begin{pmatrix} Y_{11} & Y_{12}\\ Y_{21}& Y_{22}\end{pmatrix}$ be a block matrix over a field such that the column space of $Y_{21}$ is contained in that of $Y_{22}$ and the row space of $Y_{12}$ is contained in that of $Y_{22}$. Then for every generalized inverse $Y_{22}^-$, the matrix $S = Y_{11}-Y_{12}Y_{22}^-Y_{21}$ does not depend on the choice of $Y_{22}^-$, and $\rk(Y) = \rk(Y_{22}) + \rk(S)$.
\end{lemma}
\begin{proof}
Write $Y_{21} = Y_{22}X$ and $Y_{12} = X'Y_{22}$. Then $Y_{12}Y_{22}^-Y_{21} = X'Y_{22}Y_{22}^-Y_{22}X = X'Y_{22}X$ does not depend on $Y_{22}^-$, and
$\begin{pmatrix} I & -X'\\ 0 & I\end{pmatrix} Y \begin{pmatrix} I & 0\\ -X & I\end{pmatrix} = \begin{pmatrix} S & 0\\ 0 & Y_{22}\end{pmatrix}$.
\end{proof}

\begin{lemma}[Schwartz--Zippel, subspace target]\label{lem:sz}
Let $\F$ be a finite field, $S\subseteq \F$ a subset, and $g\in\F[z_1,\dots,z_k]$ a polynomial of total degree at most $\delta$ that is not constant. If $z$ is uniform in $\F^k$, then $\Pr[g(z)\in S]\le \delta\,|S|/|\F|$.
\end{lemma}
\begin{proof}
For each $t\in S$, $g-t$ is a nonzero polynomial of degree at most $\delta$; apply the Schwartz--Zippel lemma and a union bound over $S$.
\end{proof}

\subsection{Rank metric and ideal codes}

Let $K=\Fqm$, $P\in\Fq[X]$ irreducible of degree $n$, $L=\Fq[X]/(P)\simeq\F_{q^n}$ and $R = K[X]/(P)$. We always assume $\gcd(m,n)=1$.

\begin{lemma}\label{lem:tensor}
$P$ is irreducible over $K$, $R$ is a field with $q^{mn}$ elements, and the map $K\otimes_{\Fq}L\to R$, $c\otimes\lambda(X)\mapsto c\,\lambda(X)\bmod P$, is an isomorphism of $\Fq$-algebras.
\end{lemma}
\begin{proof}
A root of $P$ generates $\F_{q^n}$ over $\Fq$, hence has degree $n/\gcd(m,n) = n$ over $K$. The map is a well-defined morphism of $\Fq$-algebras, surjective since its image contains $K$ and $X$, and both sides have dimension $mn$.
\end{proof}

We identify $R$ with $K\otimes L$. Fix an $\Fq$-basis $\alpha=(\alpha_1,\dots,\alpha_m)$ of $K$ and an $\Fq$-basis $\beta=(\beta_1,\dots,\beta_n)$ of $L$. Every $y\in R$ is uniquely written $y=\sum_{i,j}Y_{ij}\,\alpha_i\otimes\beta_j$ with $\Mat_{\alpha,\beta}(y) = (Y_{ij})\in\Fq^{m\times n}$. With $\beta$ the monomial basis, the $j$-th column of $\Mat_{\alpha,\beta}(y)$ is the vector of coordinates of the $j$-th coefficient of $y$; another basis of $L$ multiplies the matrix on the right by an invertible matrix.

\begin{definition}[Supports and rank weight]
For $y\in R$, the \emph{support} $\SuppK(y)\subseteq K$ is the smallest subspace $V$ such that $y\in V\otimes L$, i.e.\ the $\Fq$-span of the coefficients of $y$; the \emph{dual support} $\SuppL(y)\subseteq L$ is the smallest subspace $W$ such that $y\in K\otimes W$. The \emph{rank weight} of $y$ is $|y| = \dim\SuppK(y)=\dim\SuppL(y)=\rk\Mat_{\alpha,\beta}(y)$. For $V\subseteq K$ we write $V\otimes L$, or $V^n$, for the set of elements of $R$ whose coefficients lie in $V$. The support of a vector $(y_1,\dots,y_\nu)\in R^\nu$ is $\sum_i\SuppK(y_i)$ and its rank weight is the dimension of this support.
\end{definition}

The column space of $\Mat_{\alpha,\beta}(y)$ corresponds to $\SuppK(y)$ through $\alpha$ and its row space to $\SuppL(y)$ through $\beta$, which proves that the two dimensions agree.

\begin{lemma}[Support calculus]\label{lem:support}
For $x,y\in R$, $c\in K$ and $\lambda\in L$:
\begin{enumerate}[label=(\roman*)]
\item $\SuppK(xy)\subseteq\SuppK(x)\SuppK(y)$ and $\SuppL(xy)\subseteq\SuppL(x)\SuppL(y)$;
\item $\SuppK(\lambda y)\subseteq\SuppK(y)$ and $\SuppL(cy)\subseteq\SuppL(y)$, with equality if $\lambda\neq0$, resp.\ $c\neq 0$;
\item in particular $X^jy$ has the same support as $y$ for every $j$.
\end{enumerate}
\end{lemma}
\begin{proof}
Write $x=\sum_k\varepsilon_k\otimes w_k$ and $y=\sum_{k'}\varepsilon'_{k'}\otimes w'_{k'}$; then $xy=\sum_{k,k'}\varepsilon_k\varepsilon'_{k'}\otimes w_kw'_{k'}$, which gives (i). (ii) is (i) with $\SuppK(\lambda) = \Fq$, resp.\ $\SuppL(c) = \Fq$, and equality follows by multiplying by the inverse.
\end{proof}

\begin{definition}[Ideal codes]\label{def:ideal-codes}
Let $1\le k<\nu$. For $H'\in R^{(\nu-k)\times k}$, the matrix $H=(I_{\nu-k}\mid H')\in R^{(\nu-k)\times\nu}$ is an \emph{ideal parity-check matrix}, and
\[
\cC_H=\{e\in R^\nu: He^T=0\}
\]
is an \emph{ideal code}; through coefficient vectors, it is a $K$-linear code of length $\nu n$ and dimension $kn$. For $e\in R^\nu$, $He^T\in R^{\nu-k}$ is its \emph{syndrome}. A \emph{random} $[\nu n,kn]$ ideal code is obtained for a uniform $H'$. Ideal codes are stable under multiplication by $X$. We also use the generator form: for $u=(u_1,\dots,u_\nu)\in R^\nu$ with $u_1\neq0$, $\cC(u)=\{(xu_1,\dots,xu_\nu):x\in R\}$ is a $[\nu n,n]$ ideal code.
\end{definition}

\paragraph{Plaintext subspaces.} Let $\SA\subseteq K$ and $\SB\subseteq L$ be $\Fq$-subspaces of dimensions $a<m$ and $b<n$, both containing $1$. They need not be subfields.

\begin{definition}[Message space]
The message space is $\cM=\SA\otimes\SB\subseteq R$, the $\Fq$-span of the products $\alpha\beta$, $\alpha\in\SA$, $\beta\in\SB$; it has dimension $ab$.
\end{definition}

\begin{lemma}\label{lem:message-field}
Every $\mu\in\cM$ satisfies $\SuppK(\mu)\subseteq\SA$, $\SuppL(\mu)\subseteq\SB$ and $|\mu|\le\min(a,b)$. Consequently, $|\mu y|\le|\mu|\,|y|$ for all $y\in R$. If $\SA$ and $\SB$ are subfields, then $\cM$ is a subfield of $R$ isomorphic to $\F_{q^{ab}}$.
\end{lemma}
\begin{proof}
The support statements are by definition, and the bound on $|\mu y|$ is \cref{lem:support}(i). If $\SA=\F_{q^a}$ and $\SB=\F_{q^b}$, then $\cM$ is the compositum of $\SA$ and $\SB$ in the field $R$, of degree $ab$ since $\gcd(a,b)$ divides $\gcd(m,n)=1$.
\end{proof}

For $\mu\in\cM$ we write $\rho(\mu) = |\mu|$ (the tensor rank of $\mu$ in $\SA\otimes \SB$), and for a family $(\mu_i)$ we write $\Supp_{\SA}(\mu_1,\dots,\mu_t) = \sum_i\SuppK(\mu_i)\subseteq \SA$ and $\rho(\mu_1,\dots,\mu_t)$ for its dimension. Note that $\rho(\mu)=1$ for $\mu\in \SB\setminus\{0\}$ (in particular for $\mu\in\Fq^\times$), and $\rho(\cdot)\le a$ always.

\paragraph{Two choices of subspaces.} We use two kinds of plaintext spaces.
\begin{itemize}
\item \emph{Polynomial subspaces.} Write $K=\Fq[Z]/(P_K)$ with $P_K\in\Fq[Z]$ irreducible of degree $m$, and take $\SA=\Span(1,Z,\dots,Z^{a-1})$ and $\SB=\Span(1,X,\dots,X^{b-1})$, for any $a<m$ and $b<n$. The monomial bases of $K$ and $L$ are then adapted to $\SA$ and $\SB$, and the coordinates used by the decoder (\cref{sec:subdec}) are read directly from the coefficients of $y$. The space $\cM$ is stable under $\Fq$-linear combinations only: products of plaintexts lie in $\SA^2\otimes\SB^2$, of dimension $(2a-1)(2b-1)$.
\item \emph{Subfields.} If $a\mid m$ and $b\mid n$, we may take $\SA=\F_{q^a}\subseteq K$ and $\SB=\F_{q^b}\subseteq L$; since $\gcd(m,n)=1$, $\gcd(a,b)=1$. Let $Q\in L$ be a generator of $\SB$ as an $\Fq$-algebra, i.e.\ a polynomial of degree less than $n$ whose class modulo $P$ lies in $\SB$ and in no proper subfield of $\SB$; then $(1,Q,\dots,Q^{b-1})$ is an $\Fq$-basis of $\SB$, and $\cM=\Span_\SA(1,Q,\dots,Q^{b-1})\simeq\F_{q^{ab}}$. Such a $Q$ is obtained from the kernel of $\Phi^b - I$, where $\Phi$ is the matrix of $z\mapsto z^q$ on $L$; when $b$ is prime, every element of $\SB\setminus\Fq$ works. The space $\cM$ is then stable under products and under multiplication by any constant of $\cM$.
\end{itemize}
One may also mix the two, with $\SA$ a polynomial subspace and $\SB$ a subfield; $\cM$ is then stable under multiplication by the constants of $\SB$.

\paragraph{Slots.} The public-key scheme uses vectors $y=(y_1,\dots,y_k)\in R^k\simeq K\otimes L^k$. Their matrix $\Mat_{\alpha,\beta}(y)\in\Fq^{m\times kn}$ is the concatenation of the matrices of the $y_j$; its column space is $\SuppK(y)=\sum_j\SuppK(y_j)$ and its row space is the \emph{dual support} $\Supp_{L^k}(y)\subseteq L^k$, so that $|y|=\dim\SuppK(y)=\dim\Supp_{L^k}(y)$. The message space of $k$ slots is $\cM^k=\SA\otimes\SB^k$, with $\SB^k=\SB\times\dots\times\SB\subseteq L^k$ of dimension $kb$.

\subsection{Hard problems}\label{sec:problems}

We recall the search problems and define the decisional ideal assumptions used by the schemes. In all of them, ``$E\gets\Gr_w(K)$'' denotes a uniform subspace, ``$E\gets\Gr^{(1)}_w(K)$'' a uniform subspace among those containing $1$, and ``$e\gets E\otimes L$'' means that $e$ is uniform among the elements of $R$ with coefficients in $E$.

\begin{problem}[Rank Syndrome Decoding, RSD]
Given a parity-check matrix $H\in K^{(N-k)\times N}$ of a random $[N,k]$ code and a syndrome $s=He^T$ of a vector $e\in K^N$ of rank weight $w$, find $e$.
\end{problem}

\begin{problem}[Rank Support Learning, RSL~\cite{GHPT17}]
Given $H\in K^{(N-k)\times N}$ and $\mathcal{N}$ syndromes $He_1^T,\dots,He_{\mathcal{N}}^T$ of vectors $e_j\in E^N$ sharing the same support $E$ of dimension $w$, find $E$.
\end{problem}

\begin{problem}[Blockwise Rank Decoding, BRD~\cite{ABDGV24}]
Given a code $\cC\subseteq K^{n_1+\dots+n_\tau}$ and $y = c + e$ with $c\in\cC$ and $e=(e_1,\dots,e_\tau)$, where each block $e_i\in K^{n_i}$ has rank weight $r_i$ and the supports of the blocks are independent, find $e$.
\end{problem}

We first define decisional ideal RSD and RSL for an arbitrary ideal code (\cref{def:ideal-codes}).

\begin{assumption}[Decisional Ideal RSD and RSL]\label{ass:dirsl}
Let $1\le k<\nu$, $w\le m$, $\mathcal{N}\ge1$, and let $\mathcal{S}$ be either $\Gr_w(K)$ or $\Gr^{(1)}_w(K)$. Sample $H'\gets R^{(\nu-k)\times k}$ uniformly, set $H=(I_{\nu-k}\mid H')$, sample $E\gets\mathcal{S}$ and, for $j=1,\dots,\mathcal{N}$, independent $e_j\gets(E\otimes L)^\nu$.
\begin{itemize}
\item $\DIRSL_{\nu,k}(q,m,n,w,\mathcal{N})$: the distribution $\big(H',\,He_1^T,\dots,He_{\mathcal{N}}^T\big)$ is computationally indistinguishable from $\big(H',\,s_1,\dots,s_{\mathcal{N}}\big)$ with independent uniform $s_j\in R^{\nu-k}$.
\item $\DIRSD_{\nu,k}(q,m,n,w)=\DIRSL_{\nu,k}(q,m,n,w,1)$.
\end{itemize}
We write $\DIRSD^{(1)}$ and $\DIRSL^{(1)}$ when $\mathcal{S}=\Gr^{(1)}_w(K)$. In this paper $k=1$, and we drop it from the notation: $\DIRSD_\nu$, $\DIRSL_\nu$.
\end{assumption}

The schemes use the following specializations, where $k\ge1$ is the number of key syndromes of the public-key scheme.
\begin{itemize}
\item \emph{Key of the public-key scheme:} $\DIRSL^{(1)}_2(q,m,n,w,k)$, which is $\DIRSD^{(1)}_2(q,m,n,w)$ for $k=1$. Here $H=(1\mid h)$ and the syndrome of $(x_j,y_j)$ is $x_j+hy_j$: the tuple $(h,x_1+hy_1,\dots,x_k+hy_k)$ with $x_j,y_j\gets F\otimes L$ and a common $F\gets\Gr^{(1)}_w(K)$ is indistinguishable from uniform.
\item \emph{Ciphertexts of the public-key scheme:} $\DIRSD_{k+2}(q,m,n,r)$ and, for batches of $\ell$ ciphertexts sharing a support, $\DIRSL_{k+2}(q,m,n,r,\ell)$. Here $H'=(h,s_1,\dots,s_k)^T$ and
\[
H=\left(I_{k+1}\ \middle|\ \begin{matrix}h\\ s_1\\ \vdots\\ s_k\end{matrix}\right),\qquad H\,(r_1,e_1,\dots,e_k,r_2)^T=(r_1+hr_2,\ e_1+s_1r_2,\ \dots,\ e_k+s_kr_2),
\]
which is the core $(u,v_1-\mu_1,\dots,v_k-\mu_k)$ of a ciphertext. For $k=1$ this is the $[3n,n]$ code of RQC.
\end{itemize}

\begin{remark}[Ideal shifts]\label{rem:shifts}
By \cref{lem:support}(iii), $H(X^je)^T=X^j\,He^T$ and $X^je$ has the same support as $e$. Hence $\mathcal{N}$ samples of $\DIRSL_{\nu,k}$ give, through the shifts $X^j$, $\mathcal{N}n$ syndromes of the $[\nu n,kn]$ code over $K$ with errors of support $E$: a $\DIRSL_{\nu,k}$ instance with $\mathcal{N}$ samples is an RSL instance with $\mathcal{N}n$ syndromes, which are correlated rather than independent. For $\mathcal{N}=1$ this is the situation of every ideal-code scheme. As usual, we use the generic problems to estimate the costs (\cref{sec:attacks}), and we do not claim search-to-decision reductions.
\end{remark}

The secret-key scheme relies on a different problem, in which every sample has its own support.

\begin{assumption}[Decisional Ideal Blockwise Rank Decoding, $\DIBRD(q,m,n,r,\tau)$]\label{ass:dibrd}
Let $s\gets R$ be uniform. For $i=1,\dots,\tau$, let $u_i\gets R$, $E_i\gets\Gr_r(K)$ and $e_i\gets E_i\otimes L$ be independent. The distribution $\big((u_i, su_i+e_i)\big)_{i\le\tau}$ is computationally indistinguishable from the uniform distribution on $R^{2\tau}$.
\end{assumption}

The associated search problem is blockwise rank decoding in an ideal code: assuming $u_1$ invertible, $v_i = a_i x + e_i$ with $x=su_1$ and $a_i = u_iu_1^{-1}$, so $(v_1,\dots,v_\tau)$ is a codeword of the random ideal code $\cC(1,a_2,\dots,a_\tau)$ of length $\tau n$ and dimension $n$, plus an error made of $\tau$ blocks of length $n$ and rank $r$ with independent supports. It is the ideal version of the Learning with Rank Errors (LRE) problem of~\cite{BBCGH18}; we use the blockwise decoding terminology because it names the geometry exploited by the attacks.

\subsection{Somewhat homomorphic encryption}

\begin{definition}[SHE]
A secret-key SHE scheme with message space $\cM$ for a class $\cF$ of circuits consists of algorithms $\KeyGen(1^\lambda,\cF)\to\sk$, $\Enc(\sk,\mu)\to\ct$, $\Eval(f,\ct_1,\dots,\ct_N)\to\ct_f$ for $f\in\cF$ with $N$ inputs, and $\Dec(\sk,\ct)\to\mu\in\cM\cup\{\bot\}$. In a public-key SHE, $\KeyGen$ outputs $(\pk,\sk)$, encryption uses $\pk$ and $\Eval$ may use $\pk$.
\end{definition}

The class $\cF$ is given at key generation and the parameters, including the plaintext space, depend on it, as in leveled schemes. Our circuits are polynomials of degree at most two (higher degrees are discussed in \cref{rem:higher-degree}), written in normal form
\begin{equation}\label{eq:circuit}
f(M) = c_0 + \sum_{i}c_iM_i + \sum_{i\le j}c_{ij}M_iM_j,
\end{equation}
whose coefficients are such that $f$ maps $\cM^N$ to $\cM$: with arbitrary subspaces $\SA$ and $\SB$, $f$ is affine with $c_0\in\cM$ and $c_i\in\Fq$ (or $c_i\in\SB$ if $\SB$ is a subfield); when $\SA$ and $\SB$ are subfields, all coefficients may be taken in $\cM$ (\cref{rem:subfields}).

\begin{definition}[Fixed-circuit correctness]
The scheme is $\epsilon$-correct for $\cF$ if for every $f\in\cF$ and all messages $\mu_1,\dots,\mu_N$ chosen independently of the randomness of the scheme,
\[
\Pr\big[\Dec(\sk,\Eval(f,\Enc(\mu_1),\dots,\Enc(\mu_N)))\neq f(\mu_1,\dots,\mu_N)\big]\le\epsilon,
\]
the probability being over the key generation and the encryptions. A predeclared family of circuits is handled by a union bound; circuits chosen adaptively as a function of the ciphertexts are outside this definition. Circuit privacy is defined and studied in \cref{sec:privacy}.
\end{definition}

\begin{definition}[IND-CPA, secret key]
In the game $\mathsf{IND\text{-}CPA}^{\mathsf{SK}}$, the challenger samples $\sk\gets\KeyGen(1^\lambda,\cF)$ and $\beta\gets\{0,1\}$. The adversary has access to an encryption oracle $\Enc(\sk,\cdot)$ and makes one challenge query $(\mu_0,\mu_1)$, answered by $\Enc(\sk,\mu_\beta)$; it outputs $\beta'$. Its advantage is $|2\Pr[\beta'=\beta]-1|$. We count the total number $\tau$ of encryptions, challenge included.
\end{definition}

\begin{definition}[IND-CPA with batched senders]\label{def:ind-cpa-batch}
For a public-key scheme in which an honest sender keeps a private state (\cref{sec:pk}), the game $\mathsf{IND\text{-}CPA}^{\mathsf{PK}}_{\ell}$ is as follows. The challenger samples $(\pk,\sk)$ and $\beta$, and gives $\pk$ to the adversary. The adversary may query a sending oracle on messages $\mu$, answered by the honest stateful sender, and makes one challenge query $(\mu_0,\mu_1)$, answered by the same sender on $\mu_\beta$. All answers are grouped by the sender into at most $G$ batches of at most $\ell$ ciphertexts. The adversary outputs $\beta'$. For $\ell=1$ the sender is stateless and the game is equivalent to the usual IND-CPA game.
\end{definition}

The sending oracle models the fact that the adversary may see other ciphertexts of the challenge's batch, which she cannot produce herself since she does not know the batch support.

% ==================================================================
\section{Subspace message recovery}\label{sec:subdec}
% ==================================================================

In this section $k\ge1$, $\SA\subseteq K$ and $\SB\subseteq L$ are arbitrary subspaces of dimensions $a$ and $b$ (\cref{sec:prelim}), and $y=\mu+e\in R^k$ with $\mu\in\cM^k=\SA\otimes\SB^k$ and $e\in R^k$ of rank weight $D$. The secret-key scheme uses $k=1$; the public-key scheme with $k$ key syndromes decodes its $k$ slots jointly. The decoder receives $y$ only. Nothing in this section uses a multiplicative structure of $\SA$ or $\SB$. We start from the decoding of simple codes (\cref{sec:simple}), then give the decoder (\cref{alg:subdec}) and its exact conditions of correctness.

\subsection{From simple codes to two dimensions}\label{sec:simple}

Our decoder can be seen as the decoding of a \emph{simple code} in two dimensions. We first recall simple codes, then transpose their decoding to the plaintext space $\SA\otimes\SB$, and finally make the two dimensions symmetric with a Schur complement.

\paragraph{Simple codes.} Gaborit, Hauteville, Phan and Tillich~\cite{GHPT17} introduced simple codes for the decryption of their rank-based IBE. Up to the ordering of the coordinates, an $[N,\kappa]$ code over $\Fqm$ is $(N,\kappa,t)$-simple if it has a parity-check matrix
\[
H=\begin{pmatrix} I_t & 0 & 0\\ 0 & I_{N-\kappa-t} & R\end{pmatrix}\in\Fqm^{(N-\kappa)\times N},\qquad R\in\Fqm^{(N-\kappa-t)\times\kappa},
\]
with $R$ random. For an error $e$ of rank $w$ and support $E$, the syndrome $s=He$ has two parts. Its first $t$ coordinates are the first $t$ coordinates of $e$ \emph{in the clear}, and they generate $E$ with probability about $1-q^{-(t-w+1)}$, which requires $t\ge w$. Once $E$ is known, each other coordinate of $e$ is written in a basis of $E$, and the last $N-\kappa-t$ syndrome coordinates give $(N-\kappa-t)m$ linear equations over $\Fq$ in the $(N-t)w$ unknown coordinates, which determine $e$ when the system has full rank. Decoding thus has two steps: the clear coordinates give the support, and the remaining redundancy gives a linear system with a known support.

\paragraph{One dimension: the columns outside $\SB$.} Let $y=\mu+e\in R^k$ as above, and fix an $\Fq$-basis $\beta$ of $L^k$ whose first $kb$ vectors form a basis of $\SB^k$. Writing $y=\sum_{j\le kn}y_j\otimes\beta_j$ views $y$ as a vector $(y_j)_j$ of $K^{kn}$, and $\cM^k=\SA\otimes\SB^k$ as the set of vectors whose last $k(n-b)$ coordinates vanish and whose first $kb$ coordinates lie in $\SA$. The last $k(n-b)$ coordinates of $y$ are coordinates of $e$ in the clear, as in a simple code. Equivalently, let $\pi:L\to L/\SB$ be the projection and $\varphi=\mathrm{id}_K\otimes\pi^k$: it is $K$-linear and vanishes on $K\otimes\SB^k\supseteq\cM^k$, so $\varphi(y)=\varphi(e)$. The decoding of a simple code then transposes as follows.
\begin{enumerate}[label=(\arabic*)]
\item \emph{Support.} The clear coordinates $y_j=e_j$, $j>kb$, span a subspace of $\SuppK(e)$, with equality if and only if $\Supp_{L^k}(e)\cap\SB^k=\{0\}$: then $\SuppK(\varphi(e))=\SuppK(e)$. For a uniform noise of rank $r$, this fails with probability at most $q^{r-k(n-b)}/(q-1)$, the analogue of $q^{-(t-w+1)}$ with $k(n-b)$ clear coordinates in place of $t$.
\item \emph{Linear system.} For $j\le kb$, $y_j=\mu_j+e_j$ with $\mu_j\in\SA$ and $e_j\in\SuppK(e)$. In a basis of $K$ whose first $a$ vectors span $\SA$, the last $m-a$ coordinates of $y_j$ are those of $e_j$: they give $m-a$ linear equations over $\Fq$ in the $D$ coordinates of $e_j$ in a basis of $\SuppK(e)$, and this system determines $e_j$, hence $\mu_j=y_j-e_j$, if and only if $\SuppK(e)\cap\SA=\{0\}$. The $m-a$ coordinates of $K$ outside $\SA$ play the role of the parity checks of the simple code.
\end{enumerate}

\paragraph{Two dimensions.} A simple code has message-free coordinates along one axis only, its positions. The plaintext space $\SA\otimes\SB$ is message-free along both axes of the tensor product: in the bases above, $y$ is an $m\times kn$ matrix over $\Fq$ and $\mu$ vanishes outside its top-left $a\times kb$ block, so that the noise is seen in the clear on the rows outside $\SA$ and on the columns outside $\SB^k$ (\cref{fig:blocks}). The two axes are symmetric: exchanging $K$ and $L^k$, i.e.\ transposing the matrix, the clear rows reveal the dual support $\Supp_{L^k}(e)$, and the clear columns give the linear system. The Schur complement
\[
\mu_{11}=y_{11}-y_{12}\,y_{22}^-\,y_{21}
\]
performs both steps at once and in a symmetric way: the clear columns $\binom{y_{12}}{y_{22}}$ carry the support, the clear rows $(y_{21}\ y_{22})$ carry the dual support, and $y_{22}$ is the overlap of the two. It is the closed form of either two-step decoder, and it is correct under the same two conditions, which are also necessary (\cref{thm:subdec,prop:tight}). The analogy has two limits. First, a simple code is $\Fqm$-linear and its redundancy is spread by the random matrix $R$, whereas the plaintext space is only $\Fq$-linear and is not encoded at all: its message-free region is fixed by the choice of $\SA$ and $\SB$, and security rests on the decoding problems of \cref{sec:sk,sec:pk}, not on the code decoded here. Second, the two failure events of the simple code become the two conditions of \cref{thm:subdec}, one on each side of the tensor product, with failure probability at most $(q^{r-k(n-b)}+q^{a+r-m})/(q-1)$ for a uniform noise (\cref{thm:subdec-fresh}).

\subsection{Block decomposition}

Fix an $\Fq$-basis $\alpha$ of $K$ whose first $a$ vectors form a basis of $\SA$, and an $\Fq$-basis $\beta$ of $L^k$ whose first $kb$ vectors form a basis of $\SB^k$ (a basis of $\SB$ in each slot). For polynomial subspaces, $\alpha$ and $\beta$ are the monomial bases, reordered. Write
\[
\Mat_{\alpha,\beta}(y) = Y=\begin{pmatrix} Y_{11} & Y_{12}\\ Y_{21}& Y_{22}\end{pmatrix},\qquad Y_{11}\in\Fq^{a\times kb},\ Y_{22}\in\Fq^{(m-a)\times k(n-b)}.
\]
Since $\mu\in \SA\otimes \SB^k$, the matrix of $\mu$ is zero outside the top-left block, so $Y_{12},Y_{21},Y_{22}$ are the corresponding blocks of $\Mat(e)$. Recovering $\mu$ is therefore equivalent to completing the block $E_{11}$ of the rank-$D$ matrix $\Mat(e)$ from its three other blocks.

\begin{algorithm}[h]
\caption{$\SubDec(y)$ --- subspace message recovery}\label{alg:subdec}
\KwIn{$y\in R^k$; public bases $\alpha,\beta$}
\KwOut{$\mu\in\cM^k$ or $\bot$}
$Y\gets\Mat_{\alpha,\beta}(y)$, split into blocks $Y_{11},Y_{12},Y_{21},Y_{22}$\;
$D\gets\rk(Y_{22})$\;
\If{$\rk(Y_{21}\,|\,Y_{22})\ne D$ \textbf{or} $\rk\binom{Y_{12}}{Y_{22}}\neq D$}{\Return $\bot$}
compute a generalized inverse $Y_{22}^-$ (from an invertible $D\times D$ submatrix of $Y_{22}$)\;
$M_{11}\gets Y_{11}-Y_{12}Y_{22}^-Y_{21}\in\Fq^{a\times kb}$\;
\Return $\mu=\sum_{i\le a,\,j\le kb}(M_{11})_{ij}\,\alpha_i\otimes\beta_j$\;
\end{algorithm}

The cost is dominated by the rank computations on $(m-a)\times k(n-b)$ matrices of rank $D$, i.e.\ $O(kmnD)$ operations in $\Fq$ with schoolbook linear algebra, plus the change of basis $\Mat_{\alpha,\beta}$, which is free for polynomial subspaces and a fixed $n\times n$ matrix over $\Fq$ per slot otherwise.

\subsection{Exact conditions}

\begin{theorem}[Correctness of $\SubDec$]\label{thm:subdec}
Let $y=\mu+e$ with $\mu\in\cM^k$ and $|e|=D$. If
\[
\SuppK(e)\cap \SA=\{0\}\qquad\text{and}\qquad\Supp_{L^k}(e)\cap \SB^k=\{0\},
\]
then $\SubDec(y)=\mu$. Moreover, $\mu$ is then the unique $\mu'\in\cM^k$ such that $|y-\mu'|\le D$, and $|y-\mu'| = D + |\mu-\mu'|$ for all $\mu'\in\cM^k$.
\end{theorem}
\begin{proof}
Write $\Mat(e)=UW$ with $U\in\Fq^{m\times D}$ of full column rank (its columns are the coordinates of a basis of $\SuppK(e)$) and $W\in\Fq^{D\times kn}$ of full row rank (its rows are the coordinates of a basis of $\Supp_{L^k}(e)$). Split $U=\binom{U_1}{U_2}$ after $a$ rows and $W=(W_1\ W_2)$ after $kb$ columns. Then $Y_{12}=U_1W_2$, $Y_{21}=U_2W_1$ and $Y_{22}=U_2W_2$. A vector $x$ with $U_2x=0$ gives $Ux\in\binom{\ast}{0}$, i.e.\ an element of $\SuppK(e)\cap \SA$, so the first condition implies that $U_2$ has full column rank $D$. Symmetrically, the second condition implies that $W_2$ has full row rank $D$. Hence $\rk(Y_{22})=D$, and the column space of $Y_{21}$ is contained in that of $U_2$, which equals that of $Y_{22}$; likewise for the row spaces of $Y_{12}$ and $Y_{22}$. So $\SubDec$ does not return $\bot$. For any generalized inverse $G$ of $Y_{22}$, $U_2W_2GU_2W_2=U_2W_2$, and since $U_2$ has a left inverse and $W_2$ a right inverse, $W_2GU_2 = I_D$. Therefore
\[
Y_{12}GY_{21} = U_1(W_2GU_2)W_1=U_1W_1 = E_{11},
\]
and $M_{11}=Y_{11}-E_{11}$ is the matrix of $\mu$. For the second statement, apply \cref{lem:schur} to $\Mat(y-\mu')$, whose blocks differ from those of $Y$ only in the top-left one: $|y-\mu'| = \rk(Y_{22}) + \rk(\Mat(\mu)_{11}-\Mat(\mu')_{11}) = D + |\mu-\mu'|$.
\end{proof}

The conditions are necessary for unique decoding, so \cref{thm:subdec} cannot be improved without knowledge of the support.

\begin{proposition}[Tightness]\label{prop:tight}
If $\SuppK(e)\cap \SA\ne\{0\}$, there are at least $q^{kb}$ elements $\mu'\in\cM^k$ with $|y-\mu'|\le D$. If $\Supp_{L^k}(e)\cap \SB^k\ne\{0\}$, there are at least $q^a$ such elements.
\end{proposition}
\begin{proof}
Let $0\ne\alpha_0\in\SuppK(e)\cap \SA$. For each $\beta_0\in \SB^k$, $e+\alpha_0\otimes\beta_0$ has its support in $\SuppK(e)$, hence rank at most $D$, and $y - (\mu - \alpha_0\otimes\beta_0) = e+\alpha_0\otimes\beta_0$. The second case is symmetric, with $0\ne\beta_0\in\Supp_{L^k}(e)\cap \SB^k$ and $\alpha_0\in \SA$.
\end{proof}

\paragraph{The two sides.} The two conditions of \cref{thm:subdec} do not play the same role when $k>1$. The condition on $K$ involves a subspace of dimension $D$ and the subspace $\SA$ of dimension $a$ in a space of dimension $m$; it is satisfied for a random noise when $m-a$ is somewhat larger than $D$, whatever $k$. The condition on $L^k$ involves a subspace of dimension $D$ and $\SB^k$, of dimension $kb$, in a space of dimension $kn$: it only requires $k(n-b)$ to be somewhat larger than $D$. Joint decoding of $k$ slots whose noises share their support in $K$, and whose parts in $L$ are independent across the slots, therefore divides the redundancy needed on the $L$ side by $k$, while the redundancy on the $K$ side is unchanged (\cref{thm:subdec-fresh,thm:structured}). This is what the multiple key syndromes of \cref{sec:pk} exploit.

\begin{remark}[Subspaces or subfields]\label{rem:subfields}
The decoder, \cref{thm:subdec} and the failure bounds below only depend on the dimensions $a$ and $b$, not on any algebraic structure of $\SA$ and $\SB$. The structure matters for homomorphic evaluation, which must keep the plaintexts in a space known to the decoder. With arbitrary subspaces, $\cM$ is only stable under $\Fq$-linear combinations, so affine circuits with coefficients in $\Fq$ are decrypted with the same decoder, and the payload $ab$ can be as large as $(m-D-O(1))(n-D-O(1))$. For circuits with products, we take $\SA$ and $\SB$ subfields: $\cM\simeq\F_{q^{ab}}$ is then a field (\cref{lem:message-field}), products and multiplications by constants of $\cM$ stay in $\cM$, and decryption is unchanged; the price is the constraints $a\mid m$ and $b\mid n$, which force $a\le m/2$ and $b\le n/2$. Alternatively, products of polynomial subspaces can be decoded in $\SA^2\otimes\SB^2$, with $2a-1$ and $2b-1$ in place of $a$ and $b$ in the conditions; in our parameter ranges this is not better than subfields. If only $\SB$ is a subfield, affine circuits may use coefficients in $\SB$.
\end{remark}

\begin{remark}[Plaintext rank]
Every nonzero plaintext of $\SB$ (e.g.\ for $a=1$) has rank one, which gives a packing of $b$ bits (for $q=2$) at no cost in noise. Taking $a>1$ multiplies the payload by $a$; it costs nothing for additions and for multiplications by elements of $\SB$, and multiplies the cross terms $\mu_ie_j$ of products by at most $\min(a,b)$ (\cref{lem:message-field}).
\end{remark}

\subsection{Failure probability for a fresh noise}

\begin{theorem}[Fresh noise]\label{thm:subdec-fresh}
Let $\mu\in\cM^k$ be fixed, $E\gets\Gr_r(K)$ and $e=(e_1,\dots,e_k)$ with independent $e_j\gets E\otimes L$, with $r\le\min(m-a,k(n-b))$. Then
\[
\Pr[\SubDec(\mu+e)=\mu]\ \ge\ \prod_{i=0}^{r-1}\left(1-q^{i-k(n-b)}\right)\cdot\prod_{i=0}^{r-1}\frac{q^m-q^{a+i}}{q^m-q^{i}}\ \ge\ 1-\frac{q^{r-k(n-b)}+q^{a+r-m}}{q-1}.
\]
\end{theorem}
\begin{proof}
Fix a basis $(\varepsilon_1,\dots,\varepsilon_r)$ of $E$; then $e=\sum_t\varepsilon_t\otimes w_t$ with $w_1,\dots,w_r$ independent and uniform in $L^k$. We have $\SuppK(e)\subseteq E$ and $\Supp_{L^k}(e) = \Span(w_1,\dots,w_r)$. If the images of the $w_t$ in $L^k/\SB^k$ are independent, $\Supp_{L^k}(e)\cap \SB^k=\{0\}$; by \cref{lem:random-subspaces}(ii) this has probability $\prod_i(1-q^{i-k(n-b)})$. If $E\cap \SA=\{0\}$, then $\SuppK(e)\cap \SA=\{0\}$; by \cref{lem:random-subspaces}(i) this has probability $\prod_i(q^m-q^{a+i})/(q^m-q^i)$. The two events are independent, and \cref{thm:subdec} concludes. The last inequality uses the bounds of \cref{lem:random-subspaces} and $(1-x)(1-x')\ge1-x-x'$.
\end{proof}

For instance, with $q=2$, $k(n-b)\ge r+129$ and $m-a\ge r+129$, the failure probability of a fresh noise is below $2^{-128}$. If desired, the encryptor can sample $E$ conditioned on $E\cap \SA=\{0\}$, which removes the second term at a negligible statistical cost.

\subsection{Failure probability for an evaluated noise}

After homomorphic evaluation, the noise is a polynomial expression in the fresh noises and the messages. We isolate the algebraic structure that we need. In the public-key scheme, part of the randomness (the encryption randomness $r_1,r_2$) is shared by the $k$ slots, while the rest (the key components and the noises $e_j$) is specific to each slot; the definition reflects this.

\begin{definition}[Structured noise]\label{def:structured}
A random noise $Z=(Z_1,\dots,Z_k)\in R^k$ is \emph{$(\Theta,\delta_L,\delta_K)$-structured} if it can be written
\[
Z_j=\sum_{\theta\in\Theta}g_\theta(\varepsilon)\otimes P_{\theta,j}(\omega,w^{(j)}),\qquad j=1,\dots,k,
\]
where $\Theta$ is a finite index set and:
\begin{enumerate}[label=(\roman*)]
\item $\omega$ and $w^{(1)},\dots,w^{(k)}$ are tuples of independent uniform variables in $L$, the \emph{shared} and the \emph{slot} variables, and each $P_{\theta,j}\in L[\omega,w]$ is a polynomial of degree at most $\delta_L$ in $w$ such that every monomial contains a variable of $w$;
\item $\varepsilon=(\varepsilon_1,\dots,\varepsilon_{k'})$ are random variables in $K$, independent of $\omega$ and $w$, distributed as uniform variables conditioned on an event of probability at least $1/2$, and the $g_\theta\in K[\varepsilon]$ are polynomials of total degree at most $\delta_K$ without constant term.
\end{enumerate}
We call $N_Z = \Span_{\Fq}\{g_\theta(\varepsilon):\theta\in\Theta\}\subseteq K$ the \emph{generator space}; $\SuppK(Z)\subseteq N_Z$ and $\dim N_Z\le|\Theta|$. The noise is \emph{slot-uniform} if $P_{\theta,j}$ does not depend on $j$, i.e.\ the same polynomial is evaluated on the variables of each slot. For $k=1$ we may take $\omega$ empty; condition (i) then says that the $P_{\theta,1}$ have no constant term.
\end{definition}

\begin{theorem}[Decoding a structured noise]\label{thm:structured}
Let $\mu\in\cM^k$ be fixed and $Z$ be $(\Theta,\delta_L,\delta_K)$-structured. Let $\kappa=k$ if $Z$ is slot-uniform and $\kappa=1$ otherwise. Then
\[
\Pr[\SubDec(\mu+Z)\ne\mu]\ \le\ \frac{q^{|\Theta|}-1}{q-1}\,\big(\delta_L\,q^{b-n}\big)^{\kappa}\ +\ 2\delta_K\,q^{|\Theta|}\,\frac{q^a-1}{q-1}\,q^{-m}.
\]
\end{theorem}
\begin{proof}
\emph{Dual support.} Condition on $\varepsilon$ and $\omega$; then $N=N_Z$ and $D=\dim N$ are fixed. Let $(\gamma_1,\dots,\gamma_D)$ be a basis of $N$ and write $g_\theta = \sum_d c_{\theta d}\gamma_d$ with $c_{\theta d}\in\Fq$. Then $Z=\sum_d\gamma_d\otimes A_d$ with $A_d=(A_{d,1},\dots,A_{d,k})\in L^k$, $A_{d,j}=\sum_\theta c_{\theta d}P_{\theta,j}(\omega,w^{(j)})$, and $\Supp_{L^k}(Z)=\Span(A_1,\dots,A_D)$. For a nonzero $\lambda\in\Fq^D$, let $A_\lambda=\sum_d\lambda_dA_d$, whose $j$-th component is $Q_{\lambda,j}(\omega,w^{(j)})$ with $Q_{\lambda,j}=\sum_\theta\lambda^\ast(g_\theta)P_{\theta,j}$, where $\lambda^\ast$ is the linear form on $N$ mapping $\gamma_d$ to $\lambda_d$. Each $Q_{\lambda,j}(\omega,\cdot)\in L[w]$ has degree at most $\delta_L$ and no constant term by (i); if it is nonzero, it is not constant, and by \cref{lem:sz} with $S=\SB$, $\Pr[Q_{\lambda,j}(\omega,w^{(j)})\in \SB]\le\delta_Lq^{b-n}$. These events are independent for different $j$, since the slot variables are. The row space $\Supp_{L^k}(Z)=\Span(A_1,\dots,A_D)$ meets $\SB^k$ nontrivially if and only if some $A_\lambda$ lies in $\SB^k\setminus\{0\}$. If $A_\lambda\ne0$, at least one $Q_{\lambda,j}(\omega,\cdot)$ is nonzero, and all of them are nonzero if $Z$ is slot-uniform; hence $\Pr[A_\lambda\in\SB^k\setminus\{0\}]\le(\delta_Lq^{b-n})^\kappa$. A union bound over the $(q^D-1)/(q-1)\le(q^{|\Theta|}-1)/(q-1)$ projective classes of $\lambda$ gives the first term.

\emph{Support.} If $N\cap \SA\ne\{0\}$, there are $c\in\Fq^{\Theta}$ and $0\ne\alpha_0\in \SA$ with $\sum_\theta c_\theta g_\theta(\varepsilon)=\alpha_0$, and the pair $(c,\alpha_0)$ can be normalized up to $\Fq^\times$. The polynomial $\sum_\theta c_\theta g_\theta-\alpha_0$ has constant term $-\alpha_0\ne0$ and degree at most $\delta_K$; for uniform $\varepsilon$ it vanishes with probability at most $\delta_Kq^{-m}$, and at most $2\delta_Kq^{-m}$ under the conditioning. A union bound over the at most $q^{|\Theta|}(q^a-1)/(q-1)$ normalized pairs gives the second term. Outside these bad events, $\SuppK(Z)\cap \SA\subseteq N\cap \SA=\{0\}$ and $\Supp_{L^k}(Z)\cap \SB^k=\{0\}$, and \cref{thm:subdec} applies.
\end{proof}

The proof uses no assumption on the distribution of the evaluated noise: the noise coefficients are products of independent uniform variables, which are not uniform, but every bad event is the vanishing (or the membership in a small set) of a nonzero low-degree polynomial in independent uniform variables. For $k=1$ the bound has the same exponent as the heuristic estimate $q^{|\Theta|-(n-b)}$ obtained by treating the dual support of the noise as a uniform subspace. For a slot-uniform noise and $k>1$, the first term is $q^{|\Theta|-k(n-b)}$ up to the factor $\delta_L^k$: the $L$ side is amortized over the slots, while the second term does not depend on $k$. Without slot-uniformity, a combination may vanish in all slots but one, and there is no amortization. The linear independence of the polynomials $P_\theta$ is not needed: a combination whose polynomial vanishes contributes nothing to the dual support.

\begin{corollary}[Binary rule]\label{cor:rule}
Let $q=2$, $\delta_K\le4$, and $\kappa$ as in \cref{thm:structured}. If
\[
m\ge|\Theta|+a+132\qquad\text{and}\qquad \kappa(n-b)\ge|\Theta|+\kappa\log_2\delta_L+131,
\]
then $\Pr[\SubDec(\mu+Z)\neq\mu]<2^{-128}$. For $\kappa=1$ and $\delta_L\le2$, the second condition reads $n\ge|\Theta|+b+132$.
\end{corollary}
\begin{proof}
The two terms are at most $2^{|\Theta|+\kappa\log_2\delta_L+\kappa(b-n)}\le2^{-131}$ and $8\cdot2^{|\Theta|+a-m}\le2^{-129}$.
\end{proof}

% ==================================================================
\section{Secret-key SHE with fresh supports}\label{sec:sk}
% ==================================================================

\subsection{The scheme}\label{sec:sk-scheme}

The scheme is parameterized by the security parameter $\lambda$ and by the class $\cF$ of circuits to be evaluated. From $\cF$ we compute its noise dimension $D_\cF$ (\cref{def:noise-dim}), and we choose $(q,m,n,r)$ with $\gcd(m,n)=1$ and plaintext subspaces $\SA\subseteq K$, $\SB\subseteq L$ of dimensions $a,b$ --- polynomial subspaces for affine classes, subfields (with $a\mid m$, $b\mid n$) for classes with products --- such that \cref{thm:sk-correct} gives the target failure probability (for $q=2$: $m\ge D_\cF+a+132$ and $n\ge D_\cF+b+132$) and the attacks of \cref{sec:attacks} cost at least $2^\lambda$. The public parameters are $(q,m,n,P,r)$, the subspaces $\SA,\SB$ and the bases $\alpha,\beta$ of \cref{sec:subdec} (with $k=1$).

\begin{description}[leftmargin=1em]
\item[$\KeyGen(1^\lambda,\cF)$.] Choose the parameters as above, sample $s\gets R$ uniformly and output $\sk = s$.
\item[$\Enc(s,\mu)$,] $\mu\in\cM$. Sample $u\gets R$, a fresh support $E\gets\Gr_r(K)$ and $e\gets E\otimes L$. Output $\ct = (u, v)$ with $v = su+\mu+e$. We identify $\ct$ with the polynomial $c(Z) = v - uZ\in R[Z]$.
\item[$\Dec(s,c)$,] $c(Z) = \sum_{k=0}^{d}c_kZ^k\in R[Z]$. Compute $y = c(s)$ and output $\SubDec(y)$.
\end{description}

The secret is not structured: unlike in ADG, $s$ has no low-rank support, and the noise support $E$ is not part of the key. Since $c(s)=\mu+e$ for a fresh ciphertext, decryption of a fresh ciphertext is correct with the probability of \cref{thm:subdec-fresh}.

\begin{remark}[Compression]
As usual, $u$ can be generated from a short seed, so that a fresh ciphertext costs $mn\log_2q$ bits plus the seed. Evaluated ciphertexts are general elements of $R[Z]$; a ciphertext of degree $d$ has $d+1$ components of $mn\log_2q$ bits.
\end{remark}

\subsection{Homomorphic evaluation}\label{sec:sk-eval}

Evaluation is the arithmetic of $R[Z]$:
\begin{itemize}
\item $\mathsf{Add}(c,c') = c+c'$, \quad $\mathsf{AddPlain}(c,\lambda)=c+\lambda$ for $\lambda\in\cM$;
\item $\mathsf{Absorb}(c,\lambda) = \lambda c$ (plaintext absorption), for $\lambda\in\Fq$, $\lambda\in\SB$ if $\SB$ is a subfield, and $\lambda\in\cM$ if $\SA$ and $\SB$ are subfields;
\item $\mathsf{Mul}(c,c') = c\cdot c'$, of degree $\deg c+\deg c'$, when $\SA$ and $\SB$ are subfields.
\end{itemize}
Since $c\mapsto c(s)$ is a ring morphism $R[Z]\to R$, the result of evaluating a circuit computing the polynomial $f$ of \eqref{eq:circuit} is $c_f(Z)=f(c_1(Z),\dots,c_N(Z))$ whatever the circuit, and
\begin{equation}\label{eq:sk-noise}
c_f(s)=f(\mu_1+e_1,\dots,\mu_N+e_N)=f(\mu)+Z_f,\qquad Z_f=\sum_i\Gamma_ie_i+\sum_{i\le j}c_{ij}e_ie_j,
\end{equation}
with $\Gamma_i = c_i+\sum_{j}c_{\{ij\}}\mu_j$, where $c_{\{ij\}}$ denotes $c_{ij}$ or $c_{ji}$ for $i\neq j$ and $2c_{ii}$ for $j = i$. For affine circuits $\Gamma_i=c_i$. With subfields, products of plaintexts stay in the field $\cM$ and $\Gamma_i\in\cM$: this is the multiplicative packing.

\subsection{Correctness and circuit classes}\label{sec:sk-correctness}

For a fixed circuit $f$ and fixed messages, define
\begin{equation}\label{eq:sk-budget}
D_f(\mu)=\sum_{i:\Gamma_i\ne0}\rho(\Gamma_i)\,r\ +\ \sum_{i<j}\rho(c_{ij})\,r^2\ +\ \sum_i\rho(c_{ii})\,\sigma_q(r),
\qquad
\sigma_q(r)=\begin{cases}\binom{r+1}{2}&q\text{ odd},\\ r & q\text{ even},\end{cases}
\end{equation}
where $\rho(0)=0$ and $\rho(\lambda)\le\min(a,b)$ is the rank of $\lambda$ (\cref{lem:message-field}); for affine circuits with coefficients in $\Fq$ or in a subfield $\SB$, $\rho(\Gamma_i)\le1$.

\begin{definition}[Noise dimension of a class]\label{def:noise-dim}
The noise dimension of a class $\cF$ of polynomials of degree at most two is $D_\cF=\max_{f\in\cF}\max_{\mu}D_f(\mu)$, the maximum being over all messages in $\cM$.
\end{definition}

\begin{theorem}[Correctness of the secret-key scheme]\label{thm:sk-correct}
Let $f\in\cF$ and messages $\mu_1,\dots,\mu_N$ be fixed independently of the randomness, with $Nq^{r-m}\le(q-1)/2$. Then
\[
\Pr\big[\Dec(s,c_f)\neq f(\mu)\big]\ \le\ 2\,\frac{q^{D_\cF}-1}{q-1}\,q^{b-n}+4\,q^{D_\cF}\,\frac{q^a-1}{q-1}\,q^{-m}.
\]
In particular, for $q=2$, $m\ge D_\cF+a+132$ and $n\ge D_\cF+b+132$ imply a failure probability below $2^{-128}$.
\end{theorem}
\begin{proof}
We show that $Z_f$ is $(\Theta,2,2)$-structured with $|\Theta|=D_f(\mu)\le D_\cF$ and apply \cref{thm:structured}. For each input $i$, the support $E_i$ is the span of uniform $\varepsilon_{i,1},\dots,\varepsilon_{i,r}\in K$ conditioned on independence, which has probability $\rho_r(m,q)^N\ge1-Nq^{r-m}/(q-1)\ge1/2$, and $e_i = \sum_k\varepsilon_{i,k}\otimes w_{i,k}$ with $w_{i,k}$ independent uniform in $L$.

For $\lambda\in\cM$ with $\rho(\lambda)=t$, write $\lambda=\sum_{\nu=1}^{t}\alpha_\nu\otimes\gamma_\nu$ with $\alpha_\nu\in \SA$ and $\gamma_\nu\in \SB$ both linearly independent. Then
\begin{align*}
\Gamma_ie_i&=\textstyle\sum_{\nu,k}(\alpha^{(i)}_\nu\varepsilon_{i,k})\otimes(\gamma^{(i)}_\nu w_{i,k}),\\
c_{ij}e_ie_j&=\textstyle\sum_{\nu,k,k'}(\alpha^{(ij)}_\nu\varepsilon_{i,k}\varepsilon_{j,k'})\otimes(\gamma^{(ij)}_\nu w_{i,k}w_{j,k'})\quad(i<j),
\end{align*}
and $c_{ii}e_i^2=\sum_{\nu}\sum_{k\le k'}(\alpha^{(ii)}_\nu\varepsilon_{i,k}\varepsilon_{i,k'})\otimes((2-[k=k'])\gamma^{(ii)}_\nu w_{i,k}w_{i,k'})$ for $q$ odd, while for $q$ even $e_i^2=\sum_k\varepsilon_{i,k}^2\otimes w_{i,k}^2$ and $c_{ii}e_i^2=\sum_{\nu,k}(\alpha^{(ii)}_\nu\varepsilon_{i,k}^2)\otimes(\gamma^{(ii)}_\nu w_{i,k}^2)$. Let $\Theta$ index all the terms; then $|\Theta|=D_f(\mu)$, the $K$-parts have degree at most two in $\varepsilon$ without constant term, and the $L$-parts have degree at most two in $w$ without constant term. They are linearly independent over $\Fq$: the polynomials attached to different pairs $(i,k)$, triples $(i,j,k,k')$ or squares use different monomials $w_{i,k}$, $w_{i,k}w_{j,k'}$ or $w_{i,k}^2$, and for a fixed monomial the coefficients $\gamma_\nu$ (times a unit) are linearly independent over $\Fq$. \Cref{thm:structured} gives the bound, and \cref{cor:rule} the binary rule.
\end{proof}

\paragraph{Circuit classes.} Throughout the paper, and in particular in the parameter tables of \cref{sec:params}, we use the following representative classes, given in \cref{tab:sk-classes} together with their noise dimension. All coefficients are plaintext constants, and taking a coefficient in $\SB$ keeps its rank equal to one. The affine classes are used with polynomial subspaces, and their coefficients are then in $\Fq$ (in $\SB$ if $\SB$ is chosen as a subfield); the classes with products are used with subfields.
\begin{itemize}
\item $\cF^+_A$, \emph{affine functions of $A$ inputs}: weighted sums of $A$ ciphertexts (e.g.\ aggregation of $A$ records), with coefficients in $\Fq$, or in $\SB$ when $\SB$ is a subfield; we use $A\in\{4,16,64\}$. With subfields and coefficients in the whole of $\cM$, the class is denoted $\cF^{+,\cM}_A$.
\item $\cF^\times$, \emph{one product}: a product of two inputs, together with an affine function of these two inputs.
\item $\cF^{\mathrm{ip}}_P$, \emph{inner product of length $P$}: $\sum_{i\le P}c''_iM_iM'_i$ between two vectors of $P$ inputs, plus an affine part; we use $P=4$.
\item $\cF^{(2)}_t$, \emph{all degree-two polynomials of $t$ inputs}, which we only use for comparison.
\end{itemize}
In the public-key scheme, each class comes with an assignment of its inputs to batches (\cref{ex:pk-budgets}): $\cF^+_{A,\ell}$ is $\cF^+_A$ on $A$ ciphertexts of one sender with batches of $\ell$ ciphertexts; $\cF^\times_{\mathrm{same}}$ is $\cF^\times$ with both factors in one batch, and $\cF^\times_{\mathrm{cross}}$ with two independent ciphertexts; $\cF^{\mathrm{ip}}_{P,\ell}$ is $\cF^{\mathrm{ip}}_P$ between aligned batches of $\ell$ ciphertexts of two senders.

\begin{table}[h]
\centering\small
\begin{tabular}{@{}lll@{}}
\toprule
Class & Polynomials & $D_\cF$\\
\midrule
$\cF^{+}_A$ & $c_0+\sum_{i\le A}c_iM_i$, $c_i\in \Fq$ (or $\SB$) & $Ar$\\
$\cF^{+,\cM}_A$ & $c_0+\sum_{i\le A}c_iM_i$, $c_i\in\cM$ & $\min(a,b)\,Ar$\\
$\cF^{\times}$ & $c_0+c_1M_1+c_2M_2+c_{12}M_1M_2$, $c_1,c_2\in\cM$, $c_{12}\in \SB$ & $r^2+2\min(a,b)\,r$\\
$\cF^{\mathrm{ip}}_P$ & $c_0+\sum_{i\le P}(c_iM_i+c'_iM'_i+c''_iM_iM'_i)$, $c''_i\in \SB$ & $P\big(r^2+2\min(a,b)\,r\big)$\\
$\cF^{(2)}_t$ & all polynomials of degree $\le2$ in $t$ inputs, coefficients in $\cM$ & $\min(a,b)\big(tr+\binom{t}{2}r^2+t\,\sigma_q(r)\big)$\\
\bottomrule
\end{tabular}
\caption{Circuit classes for the secret-key scheme and their noise dimension. All classes but $\cF^+_A$ require subfields. For $\cF^\times$, $\Gamma_1=c_1+c_{12}\mu_2$ and $\Gamma_2=c_2+c_{12}\mu_1$ have rank at most $\min(a,b)$; additions with coefficients in $\Fq$ or $\SB$ do not depend on $a$.}
\label{tab:sk-classes}
\end{table}

\begin{remark}[No compactness]\label{rem:compact}
Definitions of FHE usually require \emph{compactness}: the size of an evaluated ciphertext must be bounded by a fixed polynomial in $\lambda$, independently of the circuit, which rules out the trivial scheme where $\Eval$ outputs the circuit together with its input ciphertexts. Our schemes are not compact. An evaluated ciphertext has at most $3mn\log_2q$ bits, independently of the number of gates once $\cF$ is fixed, but $m$ and $n$ grow with $D_\cF$, which grows linearly with the number of independently supported inputs. This growth is unavoidable with fresh supports: for a sum of $A$ fresh ciphertexts with nonzero coefficients, if $rA\ge m+\sigma$ then $E_1+\dots+E_A=K$ except with probability $q^{-\sigma}/(q-1)$ (\cref{lem:random-subspaces}(iii)), in which case the decrypted value $\sum_ic_i\mu_i+\sum_ic_ie_i$ is uniform in $R$ and independent of the messages, whatever the decryption algorithm. In particular, our schemes cannot replace the linearly homomorphic layer of CHKV~\cite{CHKV25}, whose definition requires an evaluated ciphertext of size independent of the number of variables of the affine function. \Cref{sec:trivial} shows that the schemes are nevertheless more efficient than the trivial scheme for large affine circuits on large payloads.
\end{remark}

\begin{remark}[Higher degree]\label{rem:higher-degree}
The same analysis applies to degree $d$: a monomial on $d$ fresh inputs with independent supports has its noise in $\sum_{\emptyset\ne I\subseteq[d]}\SA\prod_{i\in I}E_i$, with at most $(r+1)^d-1$ generators when the plaintext factors have rank one, and the polynomials $P_\theta$ have degree at most $d$: the noise is $(\Theta,d,d)$-structured, and \cref{thm:structured} applies. Correctness then requires $m$ and $n$ of order at least $r^d$ (only $m$ with the stateful decryption of \cref{rem:stateful}), as in ADG, where $m$ must exceed the dimension of the $d$-th power of the key support. The degree can therefore be any constant, with parameters polynomial in $r$ of degree about $d$; we only develop degree two.
\end{remark}

\begin{remark}[Stateful decryption]\label{rem:stateful}
When the decryptor is also the encryptor, as when a data owner outsources the storage of its data and computations on them, it can keep the support $E_i$ of each of its ciphertexts, i.e.\ $rm\log_2q$ bits per ciphertext, or regenerate it from the index of the ciphertext with a pseudorandom function, at the price of an additional assumption. The ciphertexts are unchanged, so \cref{thm:sk-security} still applies as long as the supports are never revealed. Let $f\in\cF$ be evaluated on known inputs, and let $N_f\subseteq K$ be the span of the $K$-parts of the generators in the proof of \cref{thm:sk-correct}, in which the basis of the support in $\SA$ of a coefficient ($\Gamma_i$ or $c_{ij}$) is replaced by a basis of $\SA$ whenever this coefficient depends on the messages or is not known to the decryptor. The decryptor can compute $N_f$; it does not depend on the messages nor on coefficients in $L$, it contains $\SuppK(Z_f)$, and its dimension is at most the value of $D_\cF$ of \cref{tab:sk-classes} with $\min(a,b)$ replaced by $a$. Write the elements of $K$ in a basis whose first $a$ vectors span $\SA$, let $B=\binom{B_1}{B_2}$ be the matrix of a basis of $N_f$, with $B_1$ made of the first $a$ rows, and $c_f(s)=\binom{y_1}{y_2}$ accordingly, as an $m\times n$ matrix over $\Fq$. If $\SA\cap N_f=\{0\}$, then $B_2$ has full column rank and
\[
f(\mu)=y_1-B_1B_2^-y_2
\]
for every left inverse $B_2^-$ of $B_2$: this is the projection of $K$ onto $\SA$ along $N_f$, applied to each column, i.e.\ the Schur complement of \cref{alg:subdec} in which the known space $N_f$ replaces the support read from the ciphertext. The second part of the proof of \cref{thm:structured} bounds $\Pr[\SA\cap N_f\ne\{0\}]$ by the second term of \cref{thm:sk-correct}, $4q^{D_\cF}\frac{q^a-1}{q-1}q^{-m}$. The $L$ side is not used: there is no condition on $n$ for correctness, $n$ is constrained by security only, and one may take $\SB=L$, i.e.\ a plaintext space $\SA\otimes L$ of dimension $an$. For $q=2$, $m\ge D_\cF+a+132$ suffices. This does not reintroduce the Brakerski barrier: the projection depends on the supports of the inputs, each used once, and there is no fixed linear decryption map.

The price is a narrower use case. The decryptor holds a state that grows with the number of ciphertexts (or a PRF key and the index of every ciphertext), and it must know which inputs, and which pairs of inputs for the products, enter the evaluated circuit; for an affine class on a fixed set of inputs, the span of the supports of all of them suffices. This excludes several encryptors sharing the key without coordinating their states, the delegation of decryption to a party that did not encrypt, evaluations whose inputs must remain hidden from the decryptor, and the public-key scheme of \cref{sec:pk}, whose receiver does not know the supports of the senders. Since $N_f$ may have a dimension proportional to the number of inputs, the projection requires linear algebra on this space, which can be precomputed from the state and from $f$ before the evaluated ciphertext is received. We give no parameters for this variant: choosing $n$ independently of $D_\cF$ leads to unbalanced parameters with $m\gg n$, outside the range analysed in \cref{sec:attacks}.
\end{remark}

\subsection{Security}\label{sec:sk-security}

\begin{theorem}[IND-CPA security]\label{thm:sk-security}
For every adversary $\mathcal{A}$ against $\mathsf{IND\text{-}CPA}^{\mathsf{SK}}$ receiving $\tau$ encryptions in total, there is a distinguisher $\mathcal{B}$ against $\DIBRD(q,m,n,r,\tau)$ with essentially the same running time such that $\Adv^{\mathsf{IND\text{-}CPA}}(\mathcal{A})\le\Adv^{\DIBRD}(\mathcal{B})$.
\end{theorem}
\begin{proof}
$\mathcal{B}$ receives $(u_i,w_i)_{i\le\tau}$ and answers the $i$-th encryption query on $\mu$ (or the challenge query, with $\mu=\mu_\beta$ for a bit $\beta$ it samples) with $(u_i,w_i+\mu)$. It outputs $1$ if $\mathcal{A}$ guesses $\beta$. If the samples follow the $\DIBRD$ distribution, this is exactly the real game. If they are uniform, the translation by $\mu$ preserves uniformity, so all ciphertexts are independent of $\beta$ and $\mathcal{A}$ has no advantage.
\end{proof}

\begin{remark}[Why the ADG attack disappears]\label{rem:no-lock}
In ADG the $\tau$ ciphertexts form an instance of length growing with $\tau$ and constant rank $w$, broken by linearization for $\tau\ge2w$. Here: (i) one ciphertext is perfectly hiding, since $su$ is uniform; (ii) after elimination of $s$, $\tau$ ciphertexts give a $[\tau n,n]$ ideal code with an error of $\tau$ blocks of rank $r$, whose total rank $\dim(E_1+\dots+E_\tau)$ equals $\tau r$ with overwhelming probability whenever $\tau r\le m$, so the ratio between the error rank and the redundancy $(\tau-1)n$ does not decrease with $\tau$; (iii) the dedicated blockwise attacks have a cost that \emph{increases} with the number of blocks used beyond three (\cref{sec:attacks-sk}), so an attacker holding many ciphertexts does no better than one holding the best two or three. The ideal shifts $X^j$ of a ciphertext preserve its support (\cref{lem:support}), so each support appears in $n$ correlated samples, which is the situation of every ideal rank-metric scheme; since each support is used once, the shifts do not accumulate across ciphertexts.
\end{remark}

\begin{remark}[Plaintext space and security]
The plaintext is added to a sample of the assumption, so the choice of $\SA$ and $\SB$ plays no role in \cref{thm:sk-security}. With subfields, it only matters through the public automorphisms of $R$ fixing $\cM$, which we discuss in \cref{sec:attacks-structure}.
\end{remark}

% ==================================================================
\section{Public-key SHE with multiple syndromes and batched supports}\label{sec:pk}
% ==================================================================

\subsection{The scheme}\label{sec:pk-scheme}

The scheme is the RQC encryption scheme~\cite{RQC18} with the message encoded in $\cM$ instead of a Gabidulin codeword, and with a key made of $k\ge1$ syndromes sharing one support, as in the Multi-UR-AG scheme of~\cite{BBBG24}. It is parameterized by $\lambda$, the \emph{number of syndromes} $k$ (with $k\le w-1$ if $k\ge2$, see \cref{sec:attacks-rsl}), the batch size $1\le\ell\le r-1$, and a class $\cF$ of circuits together with an assignment of their inputs to batches (\cref{sec:pk-correctness}). The parameters $(q,m,n,w,r)$ and the plaintext subspaces $\SA,\SB$ are chosen from the noise dimension $D_\cF$ as in \cref{sec:sk-scheme}, with $w$ the rank of the key and $r$ the rank of the encryption randomness. A plaintext is a vector $\mu=(\mu_1,\dots,\mu_k)\in\cM^k$: the scheme has $k$ \emph{slots}.

\begin{description}[leftmargin=1em]
\item[$\KeyGen(1^\lambda,\cF)$.] Choose the parameters, sample $h\gets R$ (or from a seed), $F\gets\Gr^{(1)}_w(K)$ and independent $x_j,y_j\gets F\otimes L$ for $j=1,\dots,k$. Output $\pk=(h,s_1,\dots,s_k)$ with $s_j=x_j+hy_j$, and $\sk=(y_1,\dots,y_k)$.
\item[Sender state.] An honest sender keeps a private state $(E,\kappa)$, a support $E\in\Gr_r(K)$ and a counter $\kappa$. Initially, and whenever $\kappa=\ell$, it samples a fresh $E\gets\Gr_r(K)$ and resets $\kappa\gets0$.
\item[$\Enc(\pk,\mu)$,] $\mu\in\cM^k$. Increment $\kappa$, sample $r_1,r_2,e_1,\dots,e_k\gets E\otimes L$ independently and output $c=(c_1,\dots,c_k)$ with $c_j(Z)=v_j-uZ$ and
\[
u=r_1+hr_2,\qquad v_j=s_jr_2+e_j+\mu_j\quad(j=1,\dots,k).
\]
The common element $u$ is stored once, so that a fresh ciphertext has $k+1$ elements of $R$.
\item[$\Dec(\sk,c)$.] Compute $z=(c_1(y_1),\dots,c_k(y_k))\in R^k$ and output $\SubDec(z)$, the $k$ slots being decoded jointly (\cref{sec:subdec}).
\end{description}

Only the support is shared inside a batch; the randomness $(r_1,r_2,e_1,\dots,e_k)$ is fresh for every ciphertext. For $k=\ell=1$ the sender is stateless and the scheme is exactly RQC, up to the message encoding. Losing the state is harmless: the sender starts a new batch. The receiver and the evaluator need no information on the batches, except for the choice of the class $\cF$. The public key has $k+1$ elements of $R$ ($k$ with a seeded $h$), a fresh ciphertext $k+1$ elements and carries $kab$ elements of $\Fq$.

\begin{lemma}\label{lem:pk-dec}
For a fresh ciphertext, $c_j(y_j)=\mu_j+\nu_j$ with $\nu_j=x_jr_2-r_1y_j+e_j\in(FE)\otimes L$. In particular the noise $\nu=(\nu_1,\dots,\nu_k)\in R^k$ has its support in $FE$ and $|\nu|\le wr$, whatever $k$.
\end{lemma}
\begin{proof}
$v_j-uy_j = x_jr_2+hy_jr_2+e_j+\mu_j-r_1y_j-hr_2y_j$, and \cref{lem:support} gives the support, using $1\in F$ for the term $e_j$.
\end{proof}

\paragraph{Why several syndromes.} The noises of the $k$ slots share their support $FE$ in $K$, while their parts in $L$ involve the independent key components $x_j,y_j$ and noises $e_j$. By \cref{thm:subdec-fresh,thm:structured}, joint decoding then requires $m-a$ to exceed the noise dimension as for $k=1$, but only $k(n-b)$, instead of $n-b$, on the $L$ side. A ciphertext with $k$ slots also shares $u$ among the slots. Both effects reduce the size per plaintext bit, at the price of an RSL assumption on the key. For $k=1$ the key is the RQC key, and in our parameters $k=1$ is often the best choice (\cref{sec:params}).

\subsection{Homomorphic evaluation}

Evaluation acts slot by slot: sums, plaintext additions and absorptions, and (with subfields) products in $R[Z]^k$, the decryption of slot $j$ being $c_j\mapsto c_j(y_j)$. For a polynomial $f$ as in \eqref{eq:circuit}, slot $j$ decrypts to $f(\mu_{\cdot,j})+Z_{f,j}$ with $Z_{f,j}=\sum_i\Gamma_{i,j}\nu_{i,j}+\sum_{i\le i'}c_{ii'}\nu_{i,j}\nu_{i',j}$, where $\mu_{i,j}$ and $\nu_{i,j}$ are the plaintext and the noise of input $i$ in slot $j$ and $\Gamma_{i,j}=c_i+\sum_{i'}c_{\{ii'\}}\mu_{i',j}$. We apply the same circuit, with the same coefficients, in all slots; then an evaluated affine ciphertext has a common coefficient of $Z$ in all slots, hence $k+1$ elements of $R$, and a product has a common coefficient of $Z^2$ and slot-dependent coefficients of $Z$, hence $2k+1$ elements.

\subsection{Correctness and circuit classes}\label{sec:pk-correctness}

A circuit of the public-key scheme comes with the map $g$ assigning each input to its batch. Let $\mathcal{G}_{\mathrm{lin}}$ be the set of batches containing an input with $\Gamma_{i,j}\ne0$ for some slot $j$, and for $g\in\mathcal{G}_{\mathrm{lin}}$ let $\rho_g=\rho\big((\Gamma_{i,j})_{g(i)=g,\,j\le k}\big)$, the dimension of the sum of the supports in $\SA$ of the $\Gamma_{i,j}$ over the inputs of the batch and over the slots. Let $\Pi_{\mathrm{same}}$ be the set of batches $g$ such that $c_{ii'}\neq0$ for some $i\le i'$ in $g$, and $\Pi_{\mathrm{cross}}$ the set of unordered pairs $\{g,g'\}$, $g\neq g'$, such that $c_{ii'}\ne0$ for some $i\in g$, $i'\in g'$; let $\rho_{gg'}$ be the dimension of the sum of the $\Supp_{\SA}(c_{ii'})$ over these pairs. Define
\begin{equation}\label{eq:pk-budget}
D_f(\mu)=\sum_{g\in\mathcal{G}_{\mathrm{lin}}}\rho_g\,wr+\sum_{g\in\Pi_{\mathrm{same}}}\rho_{gg}\binom{w+1}{2}\binom{r+1}{2}+\sum_{\{g,g'\}\in\Pi_{\mathrm{cross}}}\rho_{gg'}\binom{w+1}{2}r^2 ,
\end{equation}
and, as in \cref{def:noise-dim}, $D_\cF=\max_{(f,g)\in\cF}\max_\mu D_f(\mu)$. For affine circuits $\Gamma_{i,j}=c_i$ does not depend on the slot, and $D_\cF$ does not depend on $k$. With products, $\Gamma_{i,j}$ depends on the messages of slot $j$, and $\rho_g$ may grow with $k$, up to $\min(a,k\rho)$ if each slot contributes rank $\rho$. In characteristic two, squares $c_{ii}\nu_i^2$ of inputs whose batch has no other product contribute only $\rho\,wr$; we do not use this refinement.

\begin{theorem}[Correctness of the public-key scheme]\label{thm:pk-correct}
Let $(f,g)\in\cF$ and the messages be fixed independently of the randomness, and assume that the sampled key and batch supports are linearly independent tuples with probability at least $1/2$. Let $\kappa=k$ if $f$ is affine and $\kappa=1$ otherwise. Then
\[
\Pr\big[\Dec(\sk,c_f)\ne f(\mu)\big]\ \le\ \frac{q^{D_\cF}-1}{q-1}\,\big(2q^{b-n}\big)^{\kappa}+8\,q^{D_\cF}\,\frac{q^a-1}{q-1}\,q^{-m}.
\]
For $q=2$, the conditions $m\ge D_\cF+a+132$ and $\kappa(n-b)\ge D_\cF+\kappa+131$ imply a failure probability below $2^{-128}$; for $\kappa=1$ the second one reads $n\ge D_\cF+b+132$.
\end{theorem}
\begin{proof}
Let $f_1=1,f_2,\dots,f_w$ be a basis of $F$ and $\varepsilon_{g,1},\dots,\varepsilon_{g,r}$ a basis of $E_g$; the random $K$-variables are the $f_s$ ($s\ge2$) and the $\varepsilon_{g,t}$. Write $x_j=\sum_sf_s\otimes x_{j,s}$, $y_j=\sum_sf_s\otimes y_{j,s}$ and, for input $i$ of batch $g$, $r_1=\sum_t\varepsilon_{g,t}\otimes L_{i,t}$, $r_2=\sum_t\varepsilon_{g,t}\otimes R_{i,t}$, $e_j=\sum_t\varepsilon_{g,t}\otimes\epsilon_{i,j,t}$, all these $L$-variables being independent and uniform (they are fresh for every ciphertext, even inside a batch). The shared variables are the $L_{i,t},R_{i,t}$; the slot variables of slot $j$ are the $x_{j,s},y_{j,s}$ and $\epsilon_{i,j,t}$. Then
\[
\nu_{i,j}=\sum_{s,t}f_s\varepsilon_{g,t}\otimes a_{i,j,s,t},\qquad a_{i,j,s,t}=x_{j,s}R_{i,t}-y_{j,s}L_{i,t}+[s=1]\,\epsilon_{i,j,t},
\]
and every monomial of $a_{i,j,s,t}$ contains exactly one slot variable of slot $j$.

\emph{Linear part.} Let $(\alpha'_\nu)_{\nu\le\rho_g}$ be a basis of the sum of the supports in $\SA$ of the $\Gamma_{i,j}$, $g(i)=g$, $j\le k$, and $\Gamma_{i,j}=\sum_\nu\alpha'_\nu\otimes\gamma'_{i,j,\nu}$. The batch contributes the generators $\alpha'_\nu f_s\varepsilon_{g,t}$, i.e.\ $\rho_gwr$ of them, with the slot polynomials $P_{(\nu,s,t),j}=\sum_{g(i)=g}\gamma'_{i,j,\nu}a_{i,j,s,t}$, of degree one in the slot variables.

\emph{Quadratic part.} For a pair of batches $(g,g')$ (possibly equal), let $(\alpha''_\nu)$ be a basis of the sum of the $\Supp_{\SA}(c_{ii'})$ over the pairs $(i,i')$ of inputs in $g\times g'$, and $c_{ii'}=\sum_\nu\alpha''_\nu\otimes\gamma''_{ii',\nu}$. The generators are $\alpha''_\nu f_sf_{s'}\varepsilon_{g,t}\varepsilon_{g',t'}$, with $s\le s'$, and $t\le t'$ if $g=g'$, which gives the binomial counts of \eqref{eq:pk-budget}; their slot polynomials are sums of products $\gamma''_{ii',\nu}a_{i,j,s,t}a_{i',j,s',t'}$ (symmetrized), of degree two in the slot variables. For $q$ even, $\nu_{i,j}^2=\sum_{s,t}f_s^2\varepsilon_{g,t}^2\otimes a_{i,j,s,t}^2$ uses the generators $f_s^2\varepsilon_{g,t}^2$.

\emph{Conclusion.} In both parts, every monomial of a slot polynomial contains a slot variable, the slot polynomials have degree at most two in the slot variables, and the generators have degree at most four in the $K$-variables and no constant term (each contains some $\varepsilon$). So $Z_f$ is $(\Theta,2,4)$-structured with $|\Theta|\le D_\cF$. If $f$ is affine, $\Gamma_{i,j}=c_i$ and the $\gamma'_{i,j,\nu}$ do not depend on $j$, so the slot polynomials are the same polynomial evaluated on the variables of each slot: the noise is slot-uniform. \Cref{thm:structured} concludes, and \cref{cor:rule} gives the binary rule.
\end{proof}

\begin{example}[Classes for the public-key scheme]\label{ex:pk-budgets}
\begin{itemize}
\item $\cF^{+}_{A,\ell}$, affine functions of $A$ ciphertexts of one sender, with coefficients in $\Fq$ (or $\SB$): $D_\cF=\lceil A/\ell\rceil\,wr$, for every $k$, and the $L$ side is amortized over the slots.
\item $\cF^{\times}_{\mathrm{same}}$, one product of two ciphertexts of the same batch: $D_\cF=\min(a,2k\rho)\,wr+\binom{w+1}{2}\binom{r+1}{2}$ with $\rho=\min(a,b)$; for $a=k=1$ and $(w,r)=(5,5)$, $D_\cF=250$.
\item $\cF^{\times}_{\mathrm{cross}}$, one product of two independent ciphertexts: $D_\cF=2\min(a,k\rho)\,wr+\binom{w+1}{2}r^2$; for $a=k=1$ and $(w,r)=(5,5)$, $D_\cF=425$.
\item $\cF^{\mathrm{ip}}_{P,\ell}$, the sum of $P$ products $c_ic'_i$ between aligned batches of two senders:
\[D_\cF=\lceil P/\ell\rceil\Big(2\min(a,\ell k\rho)\,wr+\binom{w+1}{2}r^2\Big).\]
\end{itemize}
As in \cref{rem:compact}, the public-key scheme is not compact, the number of batches playing the role of the number of independent inputs.
\end{example}

\begin{remark}[Higher degree]\label{rem:pk-higher-degree}
As in \cref{rem:higher-degree}, the analysis extends to any constant degree $d$. A monomial on $d$ inputs of distinct batches has its noise in $\sum_{\emptyset\ne I\subseteq[d]}\SA F^{|I|}\prod_{i\in I}E_{g(i)}$, where $F^{j}$ is spanned by the products of $j$ elements of $F$ and has dimension at most $\binom{w+j-1}{j}$; with plaintext factors of rank one, this gives at most $\binom{w+d-1}{d}\big((r+1)^d-1\big)$ generators, of degree at most $2d$ in the $K$-variables, with slot polynomials of degree at most $d$, so that \cref{thm:structured} applies with $\delta_K\le2d$ and $\delta_L\le d$. Correctness then requires $m$ and $n$ of order at least $(wr)^d$.
\end{remark}

\subsection{Security}\label{sec:pk-security}

\begin{theorem}[IND-CPA with batched senders]\label{thm:pk-security}
Let $\mathcal{A}$ be an adversary in the game $\mathsf{IND\text{-}CPA}^{\mathsf{PK}}_{\ell}$ whose queries fall into at most $G$ batches. Then there are distinguishers $\mathcal{B}_1,\mathcal{B}_2$ with essentially the same running time such that
\[
\Adv^{\mathsf{IND\text{-}CPA}}(\mathcal{A})\le\Adv^{\DIRSL^{(1)}_2(q,m,n,w,k)}(\mathcal{B}_1)+G\cdot\Adv^{\DIRSL_{k+2}(q,m,n,r,\ell)}(\mathcal{B}_2).
\]
For $k=1$ the first assumption is $\DIRSD^{(1)}_2(q,m,n,w)$, and for $\ell=1$ the second one is $\DIRSD_{k+2}(q,m,n,r)$.
\end{theorem}
\begin{proof}
Game $0$ is the real game. In Game $1$, $(s_1,\dots,s_k)$ is replaced by a uniform element of $R^k$; a distinguisher between the two games is a distinguisher $\mathcal{B}_1$ for $\DIRSL^{(1)}_2$ with $k$ samples, which embeds its challenge $(h,s_1,\dots,s_k)$ as the public key and simulates the sender honestly since the sender only uses $\pk$. Then for $g=0,\dots,G$, hybrid $H_g$ replaces the cores $(u_i,v_{i,1}-\mu_{i,1},\dots,v_{i,k}-\mu_{i,k})$ of the ciphertexts of the first $g$ batches by uniform tuples. Between $H_g$ and $H_{g+1}$, $\mathcal{B}_2$ receives a $\DIRSL_{k+2}$ instance $\big(H'=(h,s_1,\dots,s_k)^T,(\sigma_i)_{i\le\ell}\big)$, uses $(h,s_1,\dots,s_k)$ as public key, which is distributed as in Game $1$, samples the other batches itself (uniform for the first $g$, honest for the others), and answers the queries of batch $g+1$ with $\sigma_i+(0,\mu_i)$. By the specialization of \cref{sec:problems}, $\sigma_i$ is distributed as the core of an honest ciphertext of a batch with support $E$. In $H_G$ all ciphertexts are uniform and independent of $\beta$.
\end{proof}

\begin{remark}
For $k=\ell=1$, the second term is $G\cdot\Adv^{\DIRSD_3}$, the assumption under which RQC is IND-CPA: our public-key SHE has the same security as RQC, the message encoding playing no role in the reduction. Batching replaces $\DIRSD_{k+2}$ by $\DIRSL_{k+2}$ with $\ell$ samples, i.e.\ $\ell n$ syndromes through the ideal shifts; several key syndromes replace the key assumption $\DIRSD^{(1)}_2$ by $\DIRSL^{(1)}_2$ with $k$ samples, i.e.\ $kn$ syndromes, and lengthen the ciphertext code to $[(k+2)n,n]$. The state of a sender is exactly the secret of the RSL instance; a sender whose state is compromised loses the confidentiality of the current batch only.
\end{remark}

\begin{remark}[Normalized key]
Taking $1\in F$ reduces the noise ($FE\supseteq E$ instead of $(F+\Fq)E$) at the price of a publicly known element of the key support. The unnormalized variant samples $F\gets\Gr_w(K)$, relies on $\DIRSL_2$, has noise in $(F+\Fq)E$, and replaces $w$ by $w+1$ in \eqref{eq:pk-budget}.
\end{remark}

% ==================================================================
\section{Comparison with the trivial scheme}\label{sec:trivial}
% ==================================================================

Our schemes are not compact (\cref{rem:compact}), so their usefulness must be justified by a direct comparison with the \emph{trivial scheme}, in which the inputs are encrypted with an arbitrary encryption scheme $\Pi$ and $\Eval$ outputs the circuit together with its input ciphertexts; the decryptor decrypts every input and evaluates the circuit in the clear. We show that, for affine circuits with many inputs and large payloads, both schemes of this paper are asymptotically more efficient than \emph{every} trivial scheme, whatever $\Pi$ (AES, a hybrid public-key scheme, \dots), for the size of the evaluated ciphertext and for the work of the decryptor. Throughout this section $q$ is fixed, $2^{-\kappa}$ is the target decryption failure probability, the ranks $r$ (and $w$) are those required for the target security, and $\omega\le\log_27$ is an exponent of matrix multiplication over $\Fq$; costs are counted in operations over $\Fq$. Concrete parameters for this regime are given in \cref{sec:params-large}; see \cref{ex:agg-concrete} below. When the decryptor must not learn the inputs, the trivial scheme is excluded altogether, whatever its cost: this is the object of \cref{sec:privacy}.

\subsection{A lower bound for the trivial scheme}

\begin{lemma}[Trivial scheme]\label{lem:trivial}
Let $\Pi$ be an encryption scheme with message space $\cM$, with $|\cM|=q^{ab}$, that decrypts correctly with probability at least $1-\epsilon$. Let $f=c_0+\sum_{i\le A}c_iM_i$ with $c_i\neq0$, and consider the trivial evaluation of $f$ on $A$ ciphertexts of uniform independent messages. Then:
\begin{enumerate}[label=(\roman*)]
\item the evaluated ciphertext has at least $A\big((1-\epsilon)ab\log_2q-1\big)$ bits;
\item any algorithm that computes $f(\mu)$ from it with probability at least $1-\epsilon$ reads, on average, at least $A\big((1-\epsilon)ab\log_2q-1\big)$ bits.
\end{enumerate}
\end{lemma}
\begin{proof}
Fix $i$ and the ciphertexts of all inputs but $\mu_i$. Since $c_i\neq0$, $f(\mu)$ determines $\mu_i$. An algorithm reading the bits of $\ct_i$ adaptively is a binary decision tree whose leaves determine the output, so the expected number of bits of $\ct_i$ that it reads is at least the entropy of its output, which is at least $H(\mu_i)-1-\epsilon\, ab\log_2q$ by Fano's inequality. Summing over $i$ by linearity of expectation gives (ii), and (i) follows since an algorithm cannot read more bits than its input contains.
\end{proof}

The lemma does not depend on $\Pi$: even with a perfect, rate-one cipher, the trivial evaluated ciphertext grows linearly with the number $A$ of inputs, and so does the work of the decryptor.

\subsection{Decryption cost}

\paragraph{Representation.} With polynomial subspaces, $R=\Fq[Z,X]/(P_K(Z),P(X))$, an element of $R$ is an $m\times n$ array of elements of $\Fq$ (the coefficients of the monomials $Z^iX^j$), its matrix in the monomial bases is read directly, and $\cM=\SA\otimes\SB$ is the top-left $a\times b$ block. A multiplication in $R$ costs $O(mn\log(mn)\log\log(mn))$ operations in $\Fq$, by Kronecker substitution, fast polynomial multiplication and reduction modulo $P_K$ and $P$. With subfields, the same holds in the representation $R\simeq\cM[Z,Y]/(P_K(Z),P_L(Y))$, where $K=\SA[Z]/(P_K)$ and $L=\SB[Y]/(P_L)$.

\begin{proposition}[Decryption cost]\label{prop:deccost}
Decrypting a ciphertext of degree $d\le2$ with $k$ slots, whose noise has rank $D\le\min(a,kb)$, costs
\[
O\big(k\,mn\log(mn)\log\log(mn)\big)+O\big(k\,mn\,D^{\,\omega-2}\big)
\]
operations in $\Fq$.
\end{proposition}
\begin{proof}
Computing the $c_j(y_j)$ (or $c(s)$) costs $d$ multiplications in $R$ per slot. The matrix $Y_{22}$ has $m-a$ rows, $k(n-b)$ columns and rank $D$; a rank-revealing factorization $Y_{22}=U_2W_2$ with $U_2$ of full column rank and $W_2$ of full row rank costs $O(kmnD^{\omega-2})$ by the CUP decomposition of~\cite{JPS13}, and so do the rank checks of \cref{alg:subdec}. A left inverse $U_2^-$ of $U_2$ and a right inverse $W_2^-$ of $W_2$ are obtained from invertible $D\times D$ submatrices in $O((m+kn)D^{\omega-1})$, and $G=W_2^-U_2^-$ is a generalized inverse of $Y_{22}$. The correction $Y_{12}GY_{21}=(Y_{12}W_2^-)(U_2^-Y_{21})$ is a product of an $a\times k(n-b)$ by a $k(n-b)\times D$ matrix, of a $D\times(m-a)$ by an $(m-a)\times kb$ matrix, and of an $a\times D$ by a $D\times kb$ matrix, each in $O(kmnD^{\omega-2})$ by blocks.
\end{proof}

\subsection{Affine circuits with large payloads}

For affine circuits we use polynomial subspaces, so that the payload is almost the whole ciphertext: with $m=a+d$ and $n=b+d$, a ring element has $(a+d)(b+d)\log_2q$ bits for a payload of $ab\log_2q$ bits, and the ratio tends to one when $a,b\gg d$. Additive classes do not depend on $a$ and $b$ (\cref{tab:sk-classes}), which is what allows this.

\begin{theorem}[Aggregation, secret key]\label{thm:agg-sk}
Let $\cF=\cF^+_A$ be the class of affine functions of $A$ inputs with coefficients in $\Fq$, so that $D_\cF=Ar$, let $d=Ar+\kappa+4$, and let $m=a+d$, $n=b+d$ with $\gcd(m,n)=1$, with polynomial subspaces $\SA,\SB$. Then:
\begin{enumerate}[label=(\roman*)]
\item decryption fails with probability at most $2^{-\kappa}$ for every $f\in\cF$;
\item fresh and evaluated ciphertexts have $2mn\log_2q=2ab(1+d/a)(1+d/b)\log_2q$ bits, while the trivial evaluated ciphertext has at least $A((1-\epsilon)ab\log_2q-1)$ bits: the ratio is at most $\frac{2}{A}(1+\frac da)(1+\frac db)$ up to lower-order terms;
\item decryption costs $O\big(mn\log(mn)\log\log(mn)+mn\,(Ar)^{\omega-2}\big)$, while the trivial decryptor reads at least $A((1-\epsilon)ab\log_2q-1)$ bits on average.
\end{enumerate}
Consequently, when $A\to\infty$ with $a,b=\omega(Ar)$,
\[
A=\omega\big(r^{(\omega-2)/(3-\omega)}\big)\qquad\text{and}\qquad A=\omega\big(\log(mn)\log\log(mn)\big),
\]
both the size of the evaluated ciphertext and the work of the decryptor are $o(1)$ times those of any trivial scheme.
\end{theorem}
\begin{proof}
(i) We have $m-a=n-b=D_\cF+\kappa+4$, so the two terms of \cref{thm:sk-correct} are at most $2^{-\kappa-3}$ and $2^{-\kappa-2}$. (ii) An evaluated ciphertext of an affine function has degree one, hence two ring elements, and \cref{lem:trivial}(i) gives the trivial bound. (iii) is \cref{prop:deccost} and \cref{lem:trivial}(ii); the ratio of the two is $O((Ar)^{\omega-2}/A)$ up to the factor $(1+d/a)(1+d/b)$ and the term in $\log(mn)\log\log(mn)/A$. Finally, $(Ar)^{\omega-2}=o(A)$ if and only if $r^{\omega-2}=o(A^{3-\omega})$.
\end{proof}

With Strassen's algorithm, $(\omega-2)/(3-\omega)\approx4.2$, so the fan-in must grow faster than $r^{4.2}$. With schoolbook multiplication ($\omega=3$), the decryption cost per output bit is of order $Ar\ge A$, and the scheme is only more efficient than the trivial schemes whose decryption costs more than about $r$ operations per bit; the gain in evaluated ciphertext size, by a factor approaching $A/2$, does not depend on $\omega$. With a seeded $u$, fresh ciphertexts are half as large.

\begin{example}[Concrete aggregation]\label{ex:agg-concrete}
With $q=2$, $r=3$ and $A=64$, polynomial subspaces with $(m,n)=(1495,1221)$ and $(a,b)=(1171,897)$ (\cref{tab:large}) give $D_\cF=192$, $m-a=n-b=324$, a payload of $1\,050\,387$ bits (131.3~kB) per input, a decryption failure below $2^{-128}$ for every affine function of $64$ inputs with coefficients in $\Fq$, and $141.1$ bits of security against the blockwise and homogeneous MaxMinors attacks of \cref{sec:attacks-sk}. Fresh and evaluated ciphertexts have 456.3~kB, whereas the trivial evaluated ciphertext has at least $64\times131.3$~kB $=8.4$~MB, whatever the cipher: the evaluated ciphertext is $18.4$ times smaller. For the decryptor, the dominant term of \cref{prop:deccost} is about $mn\,D_\cF^{\,\omega-2}\approx 123\,ab$ with $\omega=2.81$, against at least $64\,ab$ bits read by the trivial decryptor: at $A=64$ the trivial decryptor is still cheaper by a small constant factor, and the asymptotic gain of \cref{thm:agg-sk} only appears for larger fan-in, up to constant factors.
\end{example}

\begin{remark}[A small quadratic part]\label{rem:mixed}
Products are expensive when the payload is large, since the cross terms $\mu_ie_j$ have rank up to $\min(a,b)\,r$, and they require $\cM$ to be stable under products. They are cheap when the factors are short messages of a subfield. Take $\SA$ a polynomial subspace and $\SB=\F_{q^b}$ a subfield (so that $\cM$ is stable under multiplication by $\SB$), and consider a quadratic polynomial $g$ with coefficients in $\SB$ of $t$ short inputs in $\SB$, added to an affine function of $A$ long inputs with coefficients in $\SB$. Every term of \eqref{eq:sk-budget} then has rank one, and the quadratic part adds at most $tr+\binom t2r^2+t\sigma_q(r)\le t^2r^2$ to the noise dimension, independently of $a$ and $b$. With $n=2b$ (or $3b$), the evaluated ciphertext has three ring elements, at most $9ab(1+d/a)\log_2q$ bits, so the size ratio stays $O(1/A)$, and the argument of \cref{thm:agg-sk} still shows a decryption ratio tending to zero as long as $(t^2r^2)^{\omega-2}=o(A)$, i.e.\ $t=o(A^{0.62}/r)$ with Strassen's algorithm. This covers, for instance, an aggregate of many long records together with a quadratic statistic of a few short attributes, but not general degree-two circuits on long inputs.
\end{remark}

\begin{remark}[Stateful decryption]\label{rem:trivial-stateful}
With the stateful decryption of \cref{rem:stateful}, available in the secret-key setting to a decryptor that keeps the supports of its ciphertexts, the size comparison becomes more favourable. Correctness then only requires $m\ge a+D_\cF+\kappa+2$ for $q=2$, so that we may take $\SB=L$ and choose $n$ for security only. An evaluated affine ciphertext on $A$ inputs then has $2mn\log_2q=2(a+Ar+\kappa+2)\,n\log_2q$ bits for a payload of $an\log_2q$ bits per input, whereas the trivial evaluated ciphertext has at least $A((1-\epsilon)an\log_2q-1)$ bits (\cref{lem:trivial}). The ratio is $\frac2A\big(1+\frac{Ar+\kappa+2}{a}\big)$ up to lower-order terms, instead of $\frac2A(1+\frac da)(1+\frac db)$ in \cref{thm:agg-sk}(ii). Hence:
\begin{enumerate}[label=(\roman*)]
\item at a fixed payload, i.e.\ fixed $a$ and $n$, the evaluated ciphertext has $\Theta(A)$ bits, like the trivial one, instead of $\Theta(A^2)$ in \cref{thm:agg-sk}, where $m$ and $n$ both grow like $Ar$; the ratio tends to $2r/a$, so the scheme is smaller than every trivial scheme for every large fan-in as soon as $a>2r$;
\item the ratio tends to $2/A$, i.e.\ a gain approaching $A/2$, as soon as $a=\omega(Ar)$, i.e.\ for a payload $\omega(Arn)$ per input, linear in $A$, whereas \cref{thm:agg-sk} needs $a,b=\omega(Ar)$, i.e.\ a payload $\omega(A^2r^2)$.
\end{enumerate}
The same holds for the small quadratic part of \cref{rem:mixed}, with three ring elements. This comparison assumes that $n$ can stay fixed while $m$ grows. The regime $m\gg n$ is outside the parameters analysed in \cref{sec:attacks}; in our estimates for the blockwise MaxMinors attacks of \cref{sec:attacks-sk}, the cost then depends on $m$ only through polynomial factors and decreases by a few bits when $m$ is multiplied by three, but we give no parameters. The comparison concerns the evaluated ciphertext only: fresh ciphertexts keep $mn\log_2q$ bits with a seeded $u$, for a payload of $an\log_2q$ bits, as in \cref{thm:agg-sk}. Finally, it does not extend to the work of the decryptor: after a precomputation that depends only on the state and on $f$, decryption multiplies an $(a+D_\cF)\times D_\cF$ matrix by a $D_\cF\times n$ matrix, which is not small compared with the $A\,an\log_2q$ bits read by the trivial decryptor when $n$ is small compared with $D_\cF$.
\end{remark}

\subsection{Public-key version}

The same analysis applies to the public-key scheme, with the trivial scheme instantiated with any public-key (e.g.\ hybrid) encryption scheme, to which \cref{lem:trivial} applies as well. For $A$ long inputs from senders using batches of $\ell$ ciphertexts and coefficients in $\Fq$, $D_\cF=\lceil A/\ell\rceil\,wr$ for every number $k$ of slots (\cref{ex:pk-budgets}).

\begin{corollary}[Aggregation, public key]\label{cor:agg-pk}
With $k$ slots, polynomial subspaces, $D=\lceil A/\ell\rceil wr$, $m=a+D+\kappa+5$ and $n=b+\lceil(D+k+\kappa+2)/k\rceil$, decryption fails with probability at most $2^{-\kappa}$ for every affine function of $A$ inputs, the public key and the fresh and evaluated ciphertexts have $(k+1)mn\log_2q$ bits for a payload of $kab\log_2q$ bits, and decryption costs $O\big(k\,mn\log(mn)\log\log(mn)+k\,mn\,D^{\omega-2}\big)$. The size ratio with the trivial scheme tends to $\frac{k+1}{kA}$ when $a,b\to\infty$, and the conclusions of \cref{thm:agg-sk} hold with $r$ replaced by $wr/\ell$.
\end{corollary}
\begin{proof}
By \cref{thm:pk-correct} with $\kappa'=k$ (affine circuits), the two terms of the failure bound are at most $2^{D+k+k(b-n)}\le2^{-\kappa-2}$ and $8q^{D+a-m}\le 2^{-\kappa-2}$ for $q=2$, and similarly for other $q$; the sizes are those of $k+1$ ring elements and the cost is \cref{prop:deccost}.
\end{proof}

% ==================================================================
\section{Circuit privacy}\label{sec:privacy}
% ==================================================================

In \cref{sec:trivial} the decryptor owns the data, the trivial scheme is secure, and only its cost is at stake. In many uses of a public-key scheme the decryptor is not entitled to the inputs: senders encrypt their data under the public key of a receiver, an evaluator computes a function whose coefficients may be its own secret, and the receiver must learn the result and nothing else. This is \emph{circuit privacy}. The trivial scheme never has this property, whatever its cost (\cref{lem:trivial-private}). We show that the public-key scheme of \cref{sec:pk} is perfectly circuit-private, without re-randomization or noise flooding, for affine circuits and for all polynomials of bidegree at most $(1,1)$ in two batches of inputs, which contain products and inner products. For affine circuits the scheme is unchanged, up to a padding of the evaluation by encryptions of zero. The bilinear class requires a modification of the scheme: the inputs are encoded in larger batches, padded with known coordinates, and the evaluation uses a completed invertible form; we do not compute parameters for this extension (\cref{rem:params-privacy}). The proofs only use the fact that the encryption randomness of a batch lives in an $L$-vector space; the decryption key gives no help to the distinguisher.

\subsection{Definition}

Since the inputs of our circuits are batches, we use the batch encryption algorithm $\BEnc$: on input $\pk$ and $(\mu_1,\dots,\mu_\ell)\in(\cM^k)^\ell$, it runs the honest sender of \cref{sec:pk-scheme} from a fresh state on $\mu_1,\dots,\mu_\ell$: it samples a fresh support $E\gets\Gr_r(K)$ and outputs the $\ell$ ciphertexts encrypted with $E$. A circuit $C$ takes $N$ inputs, each a vector of $\ell$ plaintexts encrypted as one batch. We use the simulation-based form of Gentry's notion~\cite{Gen09thesis}, in which the inputs are honestly encrypted and the distinguisher is given the secret key. Our simulators do not use $1^{|C|}$: the size of an evaluated ciphertext only depends on the class.

\begin{definition}[Circuit privacy]\label{def:circuit-privacy}
A public-key SHE scheme is \emph{statistically circuit-private} for a class $\cC$ if there is a PPT simulator $\Sim$ such that for every $\lambda$, every $(\pk,\sk)$ in the support of $\KeyGen(1^\lambda)$, every $C\in\cC$ with $N$ inputs and all messages $m_1,\dots,m_N$,
\[
\big(\Eval(\pk,C,\ct_1,\dots,\ct_N),\ \sk\big)\ \approx_s\ \big(\Sim(\pk,C(m_1,\dots,m_N),1^{|C|}),\ \sk\big),
\]
where $\ct_g\gets\BEnc(\pk,m_g)$ for $g\le N$, the probability being over the coins of $\BEnc$, $\Eval$ and $\Sim$. It is \emph{perfectly} circuit-private if the two distributions are equal.
\end{definition}

The simulator receives the value $C(m)$ only: a circuit-private evaluation hides the inputs and the circuit, in particular coefficients chosen by the evaluator. The view of the distinguisher contains $\sk$ but neither the input ciphertexts nor their randomness, which models a receiver who obtains only the evaluated ciphertext; the input ciphertexts are sent to the evaluator, who learns nothing about the inputs by IND-CPA security (\cref{thm:pk-security}). In the original formulation of~\cite{Gen09thesis}, the input ciphertexts are fixed and the probability is over the coins of $\Eval$ only; this stronger notion is discussed in \cref{rem:privacy-scope}.

\begin{lemma}[The trivial scheme is not circuit-private]\label{lem:trivial-private}
Let $\Pi$ be an encryption scheme that decrypts correctly with probability at least $1-\epsilon$, and let $\cC$ contain a circuit $C$ and messages $m\neq m'$ with $C(m)=C(m')$, for instance an affine function with two nonzero coefficients. Then the trivial scheme over $\Pi$ is not statistically circuit-private for $\cC$: for every simulator, the statistical distance is at least $1/2-\epsilon$ for $m$ or for $m'$.
\end{lemma}
\begin{proof}
Let $g$ be an input with $m_g\neq m'_g$. The test ``the decryption under $\sk$ of the $g$-th input ciphertext contained in the evaluated ciphertext is $m_g$'' accepts the trivial evaluation on $m$ with probability at least $1-\epsilon$ and on $m'$ with probability at most $\epsilon$. Hence the two trivial evaluations are at distance at least $1-2\epsilon$, while $\Sim(\pk,C(m),1^{|C|})$ and $\Sim(\pk,C(m'),1^{|C|})$ have the same distribution; by the triangle inequality, one of the two trivial evaluations is at distance at least $1/2-\epsilon$ from it.
\end{proof}

The same holds computationally, and for every scheme whose decryption algorithm needs the inputs or the coefficients of the circuit. In the setting of this section, the comparison of \cref{sec:trivial} is therefore not a matter of size: the trivial scheme is excluded by the functionality.

\subsection{The module structure of a batch}

Fix an arbitrary $\pk=(h,s_1,\dots,s_k)\in R^{k+1}$ and a support $E\in\Gr_r(K)$. The \emph{core map} of $E$ is
\[
\chi:(E\otimes L)^{k+2}\to R[Z]^k,\qquad \zeta=(r_1,r_2,e_1,\dots,e_k)\mapsto\big(s_jr_2+e_j-(r_1+hr_2)Z\big)_{j\le k}.
\]
A batch $\BEnc(\pk,(\mu_1,\dots,\mu_\ell))$ with support $E$ is $c_i=\mu_i+\chi(\zeta_i)$, $i\le\ell$, with $\zeta_1,\dots,\zeta_\ell$ independent and uniform in $(E\otimes L)^{k+2}$. The core does not depend on the message.

\begin{lemma}[Mixing a batch]\label{lem:mixing}
For every $\pk\in R^{k+1}$ and $E\in\Gr_r(K)$:
\begin{enumerate}[label=(\roman*)]
\item $E\otimes L$ is an $L$-vector space and $\chi$ is $L$-linear;
\item for every $U\in GL_\ell(L)$, the families $\big(\sum_jU_{ij}\chi(\zeta_j)\big)_{i\le\ell}$ and $\big(\chi(\zeta_i)\big)_{i\le\ell}$ have the same distribution;
\item for every nonzero $\lambda\in L^\ell$, $\sum_i\lambda_i\chi(\zeta_i)$ has the distribution of $\chi(\zeta)$ for a uniform $\zeta\in(E\otimes L)^{k+2}$.
\end{enumerate}
\end{lemma}
\begin{proof}
(i) By \cref{lem:support}(ii), $\lambda(E\otimes L)\subseteq E\otimes L$ for $\lambda\in L$, and $\chi$ is $R$-linear in $\zeta$, hence $L$-linear. (ii) The map $(\zeta_j)_j\mapsto(\sum_jU_{ij}\zeta_j)_i$ is a bijection of $((E\otimes L)^{k+2})^\ell$, of inverse given by $U^{-1}$, so it preserves the uniform distribution, and $\sum_jU_{ij}\chi(\zeta_j)=\chi(\sum_jU_{ij}\zeta_j)$ by (i). (iii) Complete $\lambda$ into a matrix $U\in GL_\ell(L)$ whose first row is $\lambda$ and apply (ii).
\end{proof}

The lemma holds for every public key, honest or not, and every support. It requires the coefficients to lie in $L$: multiplication by an element of $K\setminus\Fq$ does not preserve $E\otimes L$.

\subsection{Affine circuits}

Let $\Lambda=\Fq$ for polynomial subspaces, and $\Lambda=\SB$ when $\SB$ is a subfield. The class $\cA_{N,\ell}$ consists of the affine functions
\[
f\big(m_1,\dots,m_N\big)=c_0+\sum_{g\le N}\sum_{i\le\ell}\lambda_{g,i}\,m_{g,i},\qquad c_0\in\cM^k,\ \lambda_{g,i}\in\Lambda,
\]
of $N$ batches $m_g=(m_{g,1},\dots,m_{g,\ell})\in(\cM^k)^\ell$, applied slot by slot with the same coefficients. The private evaluation $\Eval^{\mathsf{priv}}$ computes $c_f=c_0+\sum_{g,i}\lambda_{g,i}\ct_{g,i}$ and adds a fresh ciphertext $\BEnc(\pk,0)$ (a batch of length one) for each batch $g$ whose coefficient vector $\lambda_g$ is zero.

\begin{theorem}[Affine circuits]\label{thm:priv-affine}
The public-key scheme with $\Eval^{\mathsf{priv}}$ is perfectly circuit-private for $\cA_{N,\ell}$, for every number $k$ of slots and all plaintext subspaces, with the simulator
\[
\Sim(\pk,v)=v+\sum_{g\le N}\ct^0_g,\qquad \ct^0_g\gets\BEnc(\pk,0)\ \text{independent}.
\]
This holds for every $\pk\in R^{k+1}$. The evaluation is correct with the noise dimension $D=N\,wr$ of $\cF^+_{N\ell,\ell}$ (\cref{ex:pk-budgets}).
\end{theorem}
\begin{proof}
Let $\mathcal{G}$ be the set of batches with $\lambda_g\neq0$. Then $c_f=f(m)+\sum_{g\in\mathcal{G}}\sum_i\lambda_{g,i}\chi_g(\zeta_{g,i})+\sum_{g\notin\mathcal{G}}\chi_{E'_g}(\zeta'_g)$, where the padding ciphertexts have fresh supports $E'_g$. By \cref{lem:mixing}(iii), applied conditionally on the supports, each inner sum is distributed as $\chi_{E_g}(\zeta_g)$ for a uniform $\zeta_g$; the supports and the randomness of distinct batches are independent. Hence $c_f$ is distributed as $f(m)+\sum_{g\le N}\chi_{E_g}(\zeta_g)$ with independent uniform supports and randomness, which is the distribution of $\Sim(\pk,f(m))$; it depends neither on $m$ nor on the coefficients. For correctness, $c_f$ is the evaluation of an affine function of $N$ batches with nonzero coefficients on each of them, whose noise dimension is at most $N\,wr$ by \eqref{eq:pk-budget}, and \cref{thm:pk-correct} applies.
\end{proof}

The maximum of the noise dimension over the class is reached when all coefficient vectors are nonzero, so the padding costs nothing in the parameters: the sets of \cref{tab:pk-params,tab:large} for $\cF^+_{A,\ell}$ give a circuit-private evaluation of the affine functions of $\lceil A/\ell\rceil$ batches (\cref{rem:params-privacy}).

\subsection{Bilinear circuits of two batches}

We now take $k=1$, $\SA=\Fq$ ($a=1$) and $\SB=\F_{q^b}$ a subfield, so that $\cM=\SB$ is a field contained in $L$. For $P\ge1$, the class $\cB_P$ consists of the polynomials
\[
Q(x,x')=x^TAx'+\alpha^Tx+\beta^Tx'+\gamma,\qquad A\in\SB^{P\times P},\ \alpha,\beta\in\SB^P,\ \gamma\in\SB,
\]
of two vectors $x,x'\in\SB^P$, each encrypted as one batch (by two senders, or as two batches of one sender). It contains the affine functions of the two vectors, a product $xx'$ with an affine part ($\cF^\times_{\mathrm{cross}}$ for $P=1$) and the inner products ($\cF^{\mathrm{ip}}_P$), all with $a=1$; it is therefore strictly larger than the affine circuits. With $\tilde x=(x,1)$ and $\tilde x'=(x',1)$,
\[
Q(x,x')=\tilde x^TM_Q\,\tilde x',\qquad M_Q=\begin{pmatrix}A&\alpha\\ \beta^T&\gamma\end{pmatrix}\in\SB^{(P+1)\times(P+1)}.
\]
The matrix $M_Q$ may be singular, and its rank is visible in the noise of a direct evaluation (\cref{rem:padding}). We pad the inputs so that the evaluated form is always invertible. Let $\ell=2P+2$.
\begin{description}[leftmargin=1em]
\item[Encoding.] $\BEnc^\natural(\pk,x)=\BEnc(\pk,\hat x)$ with $\hat x=(x,1,0,\dots,0)\in\SB^{\ell}$: the vector, a coordinate equal to $1$ and $P+1$ zeros, in one batch of $\ell$ ciphertexts.
\item[Evaluation.] $\Eval^\natural(\pk,Q,(c_i)_{i\le\ell},(c'_j)_{j\le\ell})=\sum_{i,j\le\ell}(\hat M_Q)_{ij}\,c_ic'_j\in R[Z]$, where
\[
\hat M_Q=\begin{pmatrix}M_Q&I_{P+1}\\ I_{P+1}&0\end{pmatrix}\in GL_\ell(\SB),\qquad \hat M_Q^{-1}=\begin{pmatrix}0&I_{P+1}\\ I_{P+1}&-M_Q\end{pmatrix}.
\]
It costs $\ell$ products in $R[Z]$ after $\ell$ affine combinations, and outputs a ciphertext of degree two, i.e.\ three elements of $R$, decrypted as usual.
\end{description}
Since the last $P+1$ coordinates of $\hat x$ and $\hat x'$ vanish, $\hat x^T\hat M_Q\hat x'=\tilde x^TM_Q\tilde x'=Q(x,x')$.

\begin{lemma}\label{lem:orbits}
Let $\ell\ge2$ and let $a,b,\tilde a,\tilde b\in L^\ell$ be nonzero with $\langle a,b\rangle=\langle\tilde a,\tilde b\rangle$. There is $W\in GL_\ell(L)$ such that $Wa=\tilde a$ and $W^{-T}b=\tilde b$.
\end{lemma}
\begin{proof}
The second condition reads $\langle Wz,\tilde b\rangle=\langle z,b\rangle$ for all $z$, i.e.\ $W$ maps the hyperplane $H=b^\perp$ onto $\tilde H=\tilde b^\perp$ and preserves the values of the linear forms $\langle\cdot,b\rangle$ and $\langle\cdot,\tilde b\rangle$. If $v=\langle a,b\rangle\neq0$, then $L^\ell=La\oplus H=L\tilde a\oplus\tilde H$; let $W$ map $a$ to $\tilde a$ and $H$ to $\tilde H$ by any isomorphism. If $v=0$, then $a\in H$ and $\tilde a\in\tilde H$; choose $z_0$ with $\langle z_0,b\rangle=1$, $\tilde z_0$ with $\langle\tilde z_0,\tilde b\rangle=1$, and complements $H=La\oplus H'$, $\tilde H=L\tilde a\oplus\tilde H'$ (here $\ell\ge2$ is used); let $W$ map $z_0\mapsto\tilde z_0$, $a\mapsto\tilde a$ and $H'$ to $\tilde H'$ by any isomorphism. In both cases the identity $\langle Wz,\tilde b\rangle=\langle z,b\rangle$ holds on a basis.
\end{proof}

\begin{theorem}[Bilinear circuits of two batches]\label{thm:priv-bilinear}
The public-key scheme with $k=1$, $\cM=\SB$, the encoding $\BEnc^\natural$ and the evaluation $\Eval^\natural$ is perfectly circuit-private for $\cB_P$, with the simulator
\[
\Sim(\pk,v)=\Eval^\natural\big(\pk,Q_v,\BEnc^\natural(\pk,0),\BEnc^\natural(\pk,0)\big),
\]
where $Q_v\in\cB_P$ is the constant polynomial $v$. This holds for every $\pk\in R^2$. Moreover:
\begin{enumerate}[label=(\roman*)]
\item (correctness) the evaluated noise has dimension at most $D=2wr+\binom{w+1}{2}r^2$, independently of $P$, and \cref{thm:pk-correct} applies with this $D$ and $\kappa=1$;
\item (security) the inputs are batches of $\ell=2P+2$ ciphertexts, and \cref{thm:pk-security} applies under $\DIRSD^{(1)}_2(q,m,n,w)$ and $\DIRSL_3(q,m,n,r,2P+2)$, with $2P+2\le r-1$.
\end{enumerate}
\end{theorem}
\begin{proof}
Write $c_i=\hat x_i+\chi_i$ and $c'_j=\hat x'_j+\chi'_j$, where $\chi=(\chi_i)_{i\le\ell}$ and $\chi'=(\chi'_j)_{j\le\ell}$ are the vectors of cores of the two batches, with independent supports $E,E'$. For $a,b\in L^\ell$ and $N\in GL_\ell(L)$, let $\Phi(a,N,b)$ denote the distribution of $(a+\chi)^TN(b+\chi')\in R[Z]$; the evaluated ciphertext is distributed as $\Phi(\hat x,\hat M_Q,\hat x')$.

\emph{Step 1.} For $U,V\in GL_\ell(L)$, the pair $(U\chi,V\chi')$ is distributed as $(\chi,\chi')$, by \cref{lem:mixing}(ii) applied to each batch conditionally on its support, and by independence of the batches. Since
\[
(a+U\chi)^TN(b+V\chi')=(U^{-1}a+\chi)^T\,U^TNV\,(V^{-1}b+\chi'),
\]
we get $\Phi(a,N,b)=\Phi(U^{-1}a,\,U^TNV,\,V^{-1}b)$.

\emph{Step 2.} With $U=I$ and $V=N^{-1}$, $\Phi(a,N,b)=\Phi(a,I,Nb)$. With $V=U^{-T}$, $\Phi(a,I,b)=\Phi(U^{-1}a,I,U^Tb)$ for every $U$.

\emph{Step 3.} Let $a=\hat x$ and $b=\hat M_Q\hat x'$. Both are nonzero, since $\hat x$ and $\hat x'$ have a coordinate equal to $1$ and $\hat M_Q$ is invertible, and $\langle a,b\rangle=Q(x,x')$. For the simulator, the inputs are $x=x'=0$, so that $\hat x=\hat x'=a_0$ with $a_0$ the $(P+1)$-th unit vector, and $b_0=\hat M_{Q_v}a_0$ is nonzero with $\langle a_0,b_0\rangle=(M_{Q_v})_{P+1,P+1}=v$. If $v=Q(x,x')$, \cref{lem:orbits} gives $W$ with $Wa=a_0$ and $W^{-T}b=b_0$; with $U=W^{-1}$, Step 2 gives $\Phi(a,I,b)=\Phi(a_0,I,b_0)$, hence
\[
\Phi(\hat x,\hat M_Q,\hat x')=\Phi(a,I,b)=\Phi(a_0,I,b_0)=\Phi(a_0,\hat M_{Q_v},a_0),
\]
which is the distribution of $\Sim(\pk,Q(x,x'))$. The argument never uses the structure of $\pk$, nor $\sk$, which is fixed.

(i) In the notation of \eqref{eq:pk-budget}, the evaluated circuit is $\sum_{i,j}(\hat M_Q)_{ij}M_iM'_j$ on two batches, with $\rho_g\le a=1$ for the two batches and $\rho_{gg'}\le1$ for the single cross pair, which gives $D$; the plaintexts and coefficients are fixed independently of the randomness. (ii) The adversary of \cref{def:ind-cpa-batch} chooses the messages, which may include the known padding coordinates.
\end{proof}

\begin{remark}[Why the padding]\label{rem:padding}
The padding coordinate $1$ makes the input vectors nonzero, and the $P+1$ zeros make $\hat M_Q$ invertible for every $Q$. Without them, the orbit of $(a,N,b)$ in Step 1 is not determined by $\langle a,b\rangle$: it also depends on the rank of $N$, which governs the quadratic term $\chi^TN\chi'$, and on whether $a$ or $Nb$ vanish. On a toy instance ($q=2$, $(m,n)=(3,2)$, $w=2$, $r=1$, $P=1$, plaintexts in $L$), the evaluations of $xx'$ at $(1,1)$ and of $xx'+1$ at $(0,0)$ on batches $(x,1)$, $(x',1)$, i.e.\ with matrices of rank one and two, are at statistical distance about $0.14$ on the pair formed by the constant and quadratic coefficients of the evaluated ciphertext, and about $0.045$ on its decryption $c(y)$ alone (estimates from $6\cdot10^6$ samples), whereas the padded evaluations of $xx'$, $x+x'$ and of the constant $1$ are indistinguishable at the precision of the experiment. The zeros can be reduced when the class is smaller: if every $M_Q$ has rank at least $P+1-t$, there are matrices $B,C$, depending on $Q$, such that $\begin{psmallmatrix}M_Q&B\\ C&0\end{psmallmatrix}$ is invertible of size $P+1+t$, and the proof applies with batches of $P+1+t$ ciphertexts. For a single public circuit the simulator knows the circuit, and a public constant may be subtracted after evaluation: for the inner product, the batches $(x,1)$ and $(x',1)$ of $P+1$ ciphertexts and the output $\langle\tilde c,\tilde c'\rangle-1$, whose form is the identity, suffice.
\end{remark}

\subsection{Discussion}

\paragraph{Comparison.} The trivial scheme is excluded (\cref{lem:trivial-private}), and so is any solution in which the decryptor needs the inputs or the circuit. In lattice-based schemes, circuit privacy is usually obtained by re-randomizing the evaluated ciphertext and flooding its noise with a noise superpolynomially larger than the evaluated one, which requires a superpolynomial modulus-to-noise ratio, or by bootstrapping; Bourse, del Pino, Minelli and Wee~\cite{BdPMW16} avoid both for a GSW-type scheme evaluating branching programs, by a dedicated analysis of the noise distribution. Here the evaluated ciphertexts are exactly simulatable as they are, because the symmetry group $GL_\ell(L)$ of a batch acts on the noise without changing the value: privacy costs nothing for affine circuits, and only the padding of the batches for the bilinear class. Circuit privacy alone does not rule out non-compact schemes, such as those derived from Yao's garbled circuits~\cite{GHV10}; our schemes are not compact either (\cref{rem:compact}), and their evaluated ciphertext has a size independent of $P$ and of the coefficients.

\begin{remark}[Scope]\label{rem:privacy-scope}
The statements rely on the following hypotheses.
\begin{enumerate}[label=(\roman*)]
\item The receiver does not see the input ciphertexts, as in \cref{def:circuit-privacy}. If it does, it decrypts them; and even a distinguisher who knows the inputs and their ciphertexts can recover the coefficients $\lambda_{g,i}$ of an affine circuit from $c_f$ by linear algebra over $L$, since $\Eval^{\mathsf{priv}}$ is deterministic on the nonzero part. Gentry's original notion, with fixed input ciphertexts, therefore requires a re-randomization; adding fresh encryptions of zero does not remove the linear relation with the inputs, and we do not know a rank-metric analogue of noise flooding. The same applies to a receiver who colludes with a sender, since the sender knows the cores of its batch.
\item Senders and evaluator are honest; malicious input ciphertexts are outside the scope.
\item Each input batch enters one evaluated ciphertext. Evaluations on disjoint sets of batches are independent, and so are their simulations; a batch shared by two evaluated ciphertexts given to the same receiver is not covered.
\item In the bilinear class, each vector is a single batch, $k=1$ and $a=1$. A vector split into several batches has only a block-diagonal symmetry group, which preserves the partial inner products of the blocks, so that their sum is not shown to be simulatable from its value alone. Several slots, or $a>1$, are not covered either, since $GL_\ell(L)$ acts in the same way on all slots and preserves the supports in $K$ of the input vectors. Products inside a batch ($x^TAx$) lead to the congruence action $A\mapsto U^TAU$, and products involving three or more batches to the action of a product of groups on a tensor; we leave these cases open.
\end{enumerate}
\end{remark}

% ==================================================================
\section{Concrete security: attacks on ideal blockwise and shared-support decoding}\label{sec:attacks}
% ==================================================================

\Cref{tab:assumption-map} summarizes the search problems behind the assumptions; we estimate the security of a parameter set by the cheapest known attack on these problems. All costs are classical, in $\log_2$ of binary operations, with linear algebra exponent $\omega=2.81$.

\begin{table}[h]
\centering\small
\begin{tabular}{@{}llp{5.6cm}l@{}}
\toprule
Scheme & Assumption & Search problem & Attacks\\
\midrule
SK, $\tau$ ciphertexts & $\DIBRD(q,m,n,r,\tau)$ & blockwise RD, $\tau'\le\tau$ blocks of length $n$ and rank $r$ & \cref{sec:attacks-sk}\\
PK, key, $k=1$ & $\DIRSD^{(1)}_2(q,m,n,w)$ & RSD $[2n,n]$, weight $w$ & \cref{sec:attacks-rsd}\\
PK, key, $k\le w-1$ & $\DIRSL^{(1)}_2(q,m,n,w,k)$ & RSL $[2n,n]$, weight $w$, $kn$ syndromes & \cref{sec:attacks-rsl}\\
PK, ciphertext, $\ell=1$ & $\DIRSD_{k+2}(q,m,n,r)$ & RSD $[(k+2)n,n]$, weight $r$ & \cref{sec:attacks-rsd}\\
PK, batch of $\ell\le r-1$ & $\DIRSL_{k+2}(q,m,n,r,\ell)$ & RSL $[(k+2)n,n]$, weight $r$, $\ell n$ syndromes & \cref{sec:attacks-rsl}\\
\bottomrule
\end{tabular}
\caption{Assumptions and the associated search problems.}
\label{tab:assumption-map}
\end{table}

\subsection{Generic rank syndrome decoding}\label{sec:attacks-rsd}

For an $[N,k]$ code over $\Fqm$ and an error of weight $w$:
\begin{itemize}
\item \emph{Combinatorial attacks}~\cite{OJ02,AGHT18} guess a subspace containing the support; the best one costs about $q^{w\lceil(k+1)m/N\rceil-m}$ times a polynomial factor.
\item \emph{Algebraic attacks}: the MaxMinors modelling~\cite{BBBGNRT20} expresses the problem as a linear system in the $\binom{N}{w}$ maximal minors of the coefficient matrix of the error, with $m\binom{N-k-1}{w}$ equations. If $m\binom{N-k-1}{w}\ge\binom{N}{w}-1$, the system is solved by linear algebra, after puncturing the code as much as this condition allows, in about $m\binom{N'-k-1}{w}\binom{N'}{w}^{\omega-1}$ operations, where $N'$ is the punctured length. Otherwise the attacker specializes $a'$ columns at a cost $q^{a'w}$ (hybrid approach) until the condition holds.
\end{itemize}
\paragraph{Tooling.} We evaluate every RSD instance with the RankSD module of the CryptographicEstimators library~\cite{EVZB24} (all its algorithms: basis enumeration, the two Ourivski--Johansson variants, GRS, improved and guessing-enhanced GRS, annulator polynomial, MaxMinors and Support-Minors), with the exponent set to $\omega=2.81$ instead of its default $3$. On the key and ciphertext instances of our public-key parameters the cheapest algorithm is MaxMinors, except for the short codes ($n\le80$) obtained with several key syndromes, where it is Support-Minors; on the homogeneous instances of the secret-key scheme (weight $2r$) it is sometimes Support-Minors, and these instances are never the binding ones. Inside the parameter searches we use our own implementation of the MaxMinors cost (puncturing chosen by bisection, then hybrid specialization), which returns exactly the library value; for instance $128.0$ bits for $(m,N,k,w)=(319,1968,984,5)$ and $136.7$ bits with $\omega=3$. The values of \cref{sec:params} are those of the library.

\subsection{Blockwise rank decoding (secret-key scheme)}\label{sec:attacks-sk}

\paragraph{The useful instances.} A single ciphertext carries no information. With $\tau'$ ciphertexts, elimination of $s$ gives the ideal code $\cC(1,a_2,\dots,a_{\tau'})$ of length $\tau'n$ and dimension $n$, and an error of $\tau'$ blocks of length $n$ and rank $r$ with independent supports. An attacker may choose any $\tau'$; we evaluate the attacks for $\tau'\in\{2,3,4,5\}$.

\paragraph{Homogeneous fallback.} Ignoring the block structure gives an RSD instance $[\tau'n,n]$ of weight $\tau'r$, evaluated as in \cref{sec:attacks-rsd}. It is always above the dedicated attacks.

\paragraph{Blockwise algebraic attacks.} The dedicated attacks of~\cite{ABDGV24} exploit the fact that the coefficient matrix of the error is block diagonal: in the MaxMinors modelling, the only nonzero maximal minors take exactly $r$ columns in each block, so there are only $\binom{n}{r}^{\tau'}$ unknowns instead of $\binom{\tau'n}{\tau'r}$, for at most $m\binom{(\tau'-1)n-1}{\tau'r}$ equations. As in the homogeneous case, the attacker punctures the code when the system is overdetermined, and specializes $a'$ columns in some blocks, at a cost $q^{a'r}$ per block, when it is underdetermined. The cost is
\[
\min\ q^{\,r\sum_ja'_j}\cdot m\binom{(\tau'-1)n-p-1}{\tau' r}\cdot\Big(\prod_{j=1}^{\tau'}\binom{n-a'_j}{r}\Big)^{\omega-1}
\]
over the punctured length $p$ and the specializations $a'_j$ satisfying the solvability condition. The number of unknowns grows like $\binom{n}{r}^{\tau'}$, so the cost in bits grows linearly with $\tau'$ once the system is overdetermined: in our parameter range the minimum is reached at $\tau'=2$, and $\tau'=3,4,5$ are more expensive (\cref{tab:sk-attacks}). This is the quantitative form of the absence of accumulation of \cref{rem:no-lock}.
We implemented the 2-block estimate (Estimate~1 of~\cite{ABDGV24}) with independent specializations $(a'_1,a'_2)$ in the two blocks and puncturing of one block, and the 3-block estimate (Estimate~2, with the number of equations $U_3$ of~\cite{ABDGV24}). On the instances $(m,n,r)=(104,103,5)$ and $(120,187,4)$, our 2-block and 3-block costs are $257.8/224.0$ and $142.1/218.9$ bits, against $257.6/223.2$ and $143.7/218.1$ bits for the values computed with the reference estimator of~\cite{ABDGV24}: the two agree within $1.6$ bits. For $\tau'\ge4$ the cost only increases (\cref{tab:sk-attacks}).

\paragraph{Blockwise combinatorial attack.} The blockwise version of the Ourivski--Johansson attack~\cite[Sec.~5.1.1]{ABDGV24} guesses the support of one block in the other one and costs $q^{(r-1)(n-r)+r}$ times a polynomial factor for two blocks of rank $r$. For $n\ge150$ it is above $400$ bits in all our parameter sets.

\paragraph{Shortening and truncating.} The hybrid shortening-and-truncating attack~\cite[Prop.~4]{ABDGV24} guesses $t$ coordinates of the error of one block, which allows to shorten the code by $t$ and to truncate the other block, and solves the resulting smaller 2-block instance by MaxMinors. It is the best attack for short blocks (a few tens of coordinates). Our implementation lets the attacker truncate any number $u\ge t$ of coordinates of the guessed block and optimizes over $(t,u)$, which is more aggressive than the reference: on $(m,n,r)=(104,35,5)$ it returns $121$ bits instead of the $146$ bits of~\cite{ABDGV24}. We use this lower value. For the block lengths $n\ge150$ of our parameters, it is always at least $15$ bits above the 2-block MaxMinors attack (\cref{tab:sk-params}).

\paragraph{Ideal shifts.} Each sample $(u,su+e)$ comes with its shifts $(X^ju,sX^ju+X^je)$, whose errors have the same support; but $u\cdot X^jv-X^ju\cdot v=0$, so a sample and its shifts carry no additional information, and since every support is used in a single ciphertext the shifts do not accumulate.

\subsection{Rank Support Learning (public-key batches and keys)}\label{sec:attacks-rsl}

A batch of $\ell$ ciphertexts is a $\DIRSL_{k+2}$ instance with $\ell$ samples, i.e.\ an RSL instance on the $[(k+2)n,n]$ code defined by $H$ with $\mathcal{N}=\ell n$ syndromes (\cref{rem:shifts}). A key with $k$ syndromes is a $\DIRSL^{(1)}_2$ instance with $k$ samples, i.e.\ an RSL instance on the $[2n,n]$ code with $\mathcal{N}=kn$ syndromes and weight $w$.
\begin{itemize}
\item \emph{Polynomial regimes.} For an $[N,k]$ code, if $\mathcal{N}\ge Nw$ the syndromes span $H(E^N)$ and $E$ follows by linear algebra~\cite{GHPT17}; Debris-Alazard and Tillich~\cite{DT18} solve RSL in polynomial time as soon as $\mathcal{N}\ge kw$. For batches the dimension is $n$, the weight $r$ and $\mathcal{N}=\ell n$, so $\ell\ge r$ is broken in polynomial time, whatever $m$ and $n$: hence the constraint $\ell\le r-1$. For the key, $\mathcal{N}=kn$ and the weight is $w$, hence the constraint $k\le w-1$. More generally, $\DIRSL_{\nu,k}$ with $\mathcal{N}$ samples is broken for $\mathcal{N}\ge kw$. The polynomial regime of~\cite{BBBG24}, $\mathcal{N}\ge(k+1)rm/(m-r)$ for a code of dimension $k$, is weaker here.
\item \emph{Combinatorial attacks}~\cite{GHPT17}, improved in~\cite{BBBG24}.
\item \emph{RSL-Minors}~\cite{BB21}: the augmented code $\cC+\Span_K(e_j)$ is shortened and a MaxMinors-type system is solved, with hybrid specialization. Near the bound $\ell=r-1$ this attack is far below the generic RSD cost, and it limits the batch size in practice.
\end{itemize}
\paragraph{Tooling and margin.} The CryptographicEstimators library has no RSL module, so we implemented both attacks. For the combinatorial attack we use the cost $q^{r(m-t)}$ with $t=\lfloor(m(N-k)-\mathcal{N})/(N-\lfloor\mathcal{N}/r\rfloor)\rfloor$ of~\cite{BBBG24}. For RSL-Minors we follow~\cite[Thm.~1]{BB21}: the attacker looks for a word of weight $r-\delta$ ($0\le\delta\le3$) in the augmented code shortened on $a'$ positions, using $\mathcal{N}'=\delta(N-r+\delta)+a'(r-\delta)+1\le\mathcal{N}$ syndromes, linearizes at bidegree $(b',1)$ with $b'\le2$ (with squarefree monomials for $q=2$), and optimizes over puncturing and hybrid specialization. We compared it with five published estimates~\cite{BB21,BBBG24}. For $(m,N,k,r)=(307,274,137,9)$ with $\mathcal{N}\in\{959,1096\}$, we obtain $185.7$ and $155.8$ bits against $187$ and $159$: slightly below, hence conservative. For $(m,N,k,r)=(319,2952,984,5)$ with $\mathcal{N}\in\{1968,2952,3936\}$, i.e.\ two to four syndromes per shift class, which is our regime, we obtain $146.4$, $142.3$ and $140.1$ bits against $138.4$, $136.4$ and $113.2$: above by $6$ to $27$ bits. Since our implementation may overestimate the attack by up to $27$ bits, we require \emph{our} RSL-Minors cost to be at least $128+27=155$ bits, on the $[(k+2)n,n]$ instance with messages and on the $[2n,n]$ instance of the $u$ parts, both with $\ell n$ syndromes, and on the key instance $[2n,n]$ with $kn$ syndromes, and the combinatorial cost to be at least $128$ bits on all of them.
Without the messages, the attacker can also use the RSL instance obtained from the $u$ parts alone, $[2n,n]$ with $\ell n$ syndromes, and the message-free instances of \cref{sec:attacks-structure}; the known-message instance dominates them. For $k=1$, the $n$ shifts of the key also form an RSL instance $[2n,n]$ with weight $w$ and $n$ syndromes; this is common to all ideal-code schemes, RQC included, and the standard practice, which we follow, is to estimate the generic RSD cost. For $k\ge2$ the key instance has $k$ independent samples and we evaluate it as an RSL instance with $kn$ syndromes, as for the batches.

\subsection{Ideal structure, subfields and composite \texorpdfstring{$m,n$}{m, n}}\label{sec:attacks-structure}

\paragraph{The ring.} Since $\gcd(m,n)=1$, $P$ is irreducible over $K$ and $R$ is a field: there is no CRT decomposition of $R$, so the projection and folding attacks of Hauteville and Tillich~\cite{HT15} on codes over non-field quotients do not apply. This is the condition that matters: if $\gcd(m,n)=d>1$, $P$ would split over $K$ into $d$ factors and the instances would decompose into $d$ components of length $n/d$.

\paragraph{Polynomial subspaces.} For affine classes the plaintext subspaces $\SA=\Span(1,\dots,Z^{a-1})$ and $\SB=\Span(1,\dots,X^{b-1})$ impose no constraint on $m$ and $n$, and no automorphism of $R$ fixes them. The plaintext is added to a sample of the assumption in \cref{thm:sk-security,thm:pk-security}, so their choice plays no role in the reductions. The message-erased instance obtained by projecting the coefficients onto a complement of $\SB$ (\cref{sec:simple}) removes $ab$ of the $mn$ coordinates of each sample and is a sub-instance of the known-message instance.

\paragraph{Composite $m$ and $n$.} The subfields used for classes with products require $a\mid m$ and $b\mid n$, so $m$ and $n$ are composite whenever $a,b>1$. The generic attacks of \cref{sec:attacks-rsd,sec:attacks-sk,sec:attacks-rsl} only depend on $(q,m,n,k,r)$ and not on the factorization of $m$ and $n$. Viewing the rank over $\F_{q^c}$ for some $c\mid m$ instead of $\Fq$ gives an error of $\F_{q^c}$-rank still equal to $r$ in general, in an ambient space of $\F_{q^c}$-dimension $m/c$, and only $m/c$ equations per minor: this is not an improvement. The supports $E$ and $F$ are uniform $\Fq$-subspaces; they must not be sampled as $\SA$-subspaces.

\paragraph{Subfields of index two and three.} For classes with products, the large-payload regime of \cref{sec:params-large} uses $m=2a$ or $n=2b$, and $n=3b$ or $m=3a$, so the plaintext subfields have index two or three. This regime does not affect the reductions: in \cref{thm:sk-security,thm:pk-security} the plaintext is added to a sample of $\DIBRD$, $\DIRSD_{k+2}$ or $\DIRSL_{k+2}$, which do not involve $\SA$ or $\SB$ at all, so the only effect of the subfields is that $m$ and $n$ have small factors. The generic attacks do not depend on the factorization of $m$ and $n$, as above. Descending to $\SA$ is even less useful when the index is small: if $[K:\SA]=2$, the $\SA$-span of a uniform $\Fq$-subspace $E$ of dimension $r\ge2$ is the whole of $K$ unless $E$ lies in one of the $q^{m/2}+1$ $\SA$-lines of $K$, which has probability about $q^{-(r-1)m/2}$; so the error has full $\SA$-rank and the reduction of the code to $\SA$ carries no low-rank structure. The same holds for index three as soon as $r\ge3$, and for $\SB$ and the dual supports. Finally, the message-erased instance obtained with the automorphism $\phi$ below removes $ab\le mn/6$ of the $mn$ coordinates of each sample, and remains a sub-instance of the known-message instance.

\paragraph{Automorphisms fixing the plaintexts.} Subfields do introduce one piece of public structure. The map $\phi=\mathrm{id}_K\otimes\mathrm{Frob}_L^{\,b}$, i.e.\ $X\mapsto X^{q^b}$, is a ring automorphism of $R$ (because $P\in\Fq[X]$), it acts on coefficient vectors through a fixed $\Fq$-matrix, hence preserves supports, and it fixes $\cM$. For a public-key ciphertext,
\[
v_j-\phi(v_j)=s_jr_2-\phi(s_j)\phi(r_2)+e_j-\phi(e_j)
\]
is a message-free equation whose unknowns $r_2,\phi(r_2),e_j,\phi(e_j)$ still have support $E$ and are related by the known linear map $\phi$; this is the ``erased-message'' instance, in which the $b$ coordinates of $L$ carrying the plaintext are deleted. It is dominated by the known-message instance, which the IND-CPA reductions already assume hard. For the secret-key scheme the same map gives $v-\phi(v)=su-\phi(s)\phi(u)+e-\phi(e)$ with the unknown $\phi(s)$, again a sub-instance of the known-message blockwise problem. The automorphism $\mathrm{Frob}_K^{\,a}\otimes\mathrm{id}_L$ also fixes $\cM$, but it maps $E$ to $E^{q^a}$, so it produces errors of rank $2r$ and is useless. Relative traces onto $\cM$ mix Frobenius conjugates of $E$ and destroy the low rank.

\paragraph{Hygiene.} The ring elements $h$ and the seeds must not lie in a proper subfield of $R$ (negligible probability for uniform $h$), $\gcd(m,n)=1$ must hold, and the supports must be uniform $\Fq$-subspaces. When subfields are used, we are not aware of any attack exploiting the intermediate fields $\SA\otimes L$ or $K\otimes \SB$ of $R$ when $P$ is irreducible over $K$; whether ideal decoding over $\F_{q^{mn}}$ with nontrivial intermediate fields has additional structure is the same kind of question as the correlation of ideal shifts, and we leave it open.

% ==================================================================
\section{Parameters and comparison}\label{sec:params}
% ==================================================================

\subsection{Method}\label{sec:params-method}

\paragraph{Circuit classes and plaintexts.} We use the classes defined in \cref{sec:sk-correctness}: $\cF^+_A$ with $A\in\{4,16,64\}$, $\cF^\times$ and $\cF^{\mathrm{ip}}_4$ in the secret-key setting, and their batched versions $\cF^+_{A,\ell}$, $\cF^\times_{\mathrm{same}}$, $\cF^\times_{\mathrm{cross}}$ and $\cF^{\mathrm{ip}}_{4,\ell}$ in the public-key setting. Affine classes use polynomial subspaces (coefficients in $\Fq$); classes with products use subfields (\cref{rem:subfields}).

\paragraph{Correctness.} We take $q=2$ and a decryption failure probability below $2^{-128}$ for every circuit of the class, i.e.\ the rules of \cref{thm:sk-correct,thm:pk-correct}:
\[
m\ge D_\cF+a+132\quad\text{and}\quad
\begin{cases}
n\ge D_\cF+b+132 & \text{(SK, and PK with products)},\\
k(n-b)\ge D_\cF+k+131 & \text{(PK, affine classes, $k$ slots)},
\end{cases}
\]
with $\gcd(m,n)=1$, and $a\mid m$, $b\mid n$ for subfields; $D_\cF$ is computed with the actual $(a,b)$ and, for products in the public-key scheme, with the joint rank of the $k$ slots (\cref{ex:pk-budgets}).

\paragraph{Security.} The target is $128$ bits against all the attacks of \cref{sec:attacks}, with $\omega=2.81$:
\begin{itemize}
\item secret key: 2-block and 3-block MaxMinors (minimum of our implementations of Estimates~1 and~2 of~\cite{ABDGV24} and of the simplified count of \cref{sec:attacks-sk}), homogeneous attacks on $[2n,n]$ with weight $2r$ (CryptographicEstimators, all algorithms), shortening and truncating, and blockwise Ourivski--Johansson;
\item public key: CryptographicEstimators (all algorithms) on the key instance $[2n,n]$ of weight $w$ and on the known-message ciphertext instance $[(k+2)n,n]$ of weight $r$; for $k\ge2$ ($k\le w-1$), the combinatorial RSL attack ($\ge128$ bits) and our RSL-Minors estimate ($\ge155$ bits, \cref{sec:attacks-rsl}) on the key instance $[2n,n]$ with $kn$ syndromes; for $\ell\ge2$ ($\ell\le r-1$), the same attacks on the $[(k+2)n,n]$ and $[2n,n]$ instances with $\ell n$ syndromes.
\end{itemize}

\paragraph{Sizes and search.} A ring element has $mn$ bits. In the secret-key scheme a fresh ciphertext has $2mn$ bits ($mn$ bits plus a seed with a seeded $u$), and an evaluated one $2mn$ bits after an affine circuit and $3mn$ bits after a product. In the public-key scheme with $k$ slots, the public key and a fresh ciphertext have $(k+1)mn$ bits, an evaluated ciphertext $(k+1)mn$ bits after an affine circuit and $(2k+1)mn$ bits after a product, for a payload of $kab$ bits. For each class and each payload target, our script enumerates $r\in\{3,4,5\}$ (secret key), or $4\le w\le10$, $4\le r\le13$, $1\le k\le\min(9,w-1)$ and $1\le\ell\le r-1$ (public key), and all $(a,b)$ with $kab$ above the target, finds the smallest $(m,n)$ satisfying the correctness rule and the cheap attacks, then checks the expensive attacks (shortening and truncating, RSL) on the candidates by increasing size. All values of \cref{tab:sk-params,tab:pk-params} were then recomputed: the RSD values with the library, the others with our scripts. Sizes are in decimal kilobytes.

\subsection{Secret-key parameters for a 32-bit payload}

\Cref{tab:sk-params} gives, for each class, the parameter set with the smallest ciphertext carrying at least 32 bits. In all rows $r=4$ is optimal: $r=3$ would need block lengths of about $500$ to resist the 2-block MaxMinors attack, while $r=5$ increases the noise. The 2-block MaxMinors attack is always the cheapest; shortening and truncating is at least $18$ bits above it, and the blockwise combinatorial attack is far above. For small payloads, subspaces bring little: compared with subfields, they only save the divisibility constraints, i.e.\ 1 to 5\% of the size of the affine rows. For classes with products, $a=1$ is optimal since the cross terms $\mu_ie_j$ have rank $\rho(\mu_i)r$. \Cref{tab:sk-attacks} shows that more than two ciphertexts do not help the attacker.

\begin{table}[h]
\centering\footnotesize
\setlength{\tabcolsep}{2.6pt}
\begin{tabular}{@{}lcccccccccccc@{}}
\toprule
Class & $\cM$ & $r$ & $(m,n)$ & $(a,b)$ & $D_\cF$ & bits & 2-block & 3-block & hom. & S/T & OJ & kB (fresh / eval.)\\
\midrule
$\cF^{+}_4$ & subsp. & 4 & (153,155) & (5,7) & 16 & 35 & 135.1 & 206.2 & 307.2 & 153.4 & 468.7 & 5.93 / 5.93\\
$\cF^{+}_{16}$ & subsp. & 4 & (201,203) & (5,7) & 64 & 35 & 142.7 & 219.5 & 235.1 & 161.9 & 613.1 & 10.20 / 10.20\\
$\cF^{+}_{64}$ & subsp. & 4 & (393,395) & (5,7) & 256 & 35 & 161.5 & 252.1 & 171.9 & 182.6 & 1190.1 & 38.81 / 38.81\\
$\cF^{\times}$ & subf. & 4 & (157,192) & (1,32) & 24 & 32 & 141.9 & 216.8 & 326.1 & 160.9 & 579.8 & 7.54 / 11.30\\
$\cF^{\mathrm{ip}}_4$ & subf. & 4 & (229,264) & (1,33) & 96 & 33 & 150.6 & 232.4 & 195.8 & 170.5 & 796.4 & 15.11 / 22.67\\
\bottomrule
\end{tabular}
\caption{Smallest secret-key parameter sets with a payload of at least 32 bits, $q=2$, decryption failure below $2^{-128}$ for every circuit of the class, unlimited number of ciphertexts per key. ``$\cM$'': polynomial subspaces or subfields. Attack costs in $\log_2$: 2- and 3-block MaxMinors~\cite{ABDGV24}, homogeneous attack on $[2n,n]$ with weight $2r$ (CryptographicEstimators), shortening and truncating (S/T), blockwise Ourivski--Johansson (OJ). Fresh ciphertexts are $2mn$ bits ($mn$ bits plus a seed with a seeded $u$); evaluated ones are $2mn$ bits for affine classes and $3mn$ bits after products.}
\label{tab:sk-params}
\end{table}

\begin{table}[h]
\centering\footnotesize
\begin{tabular}{@{}lcccc@{}}
\toprule
$(m,n,r)$ & $\tau'=2$ & $\tau'=3$ & $\tau'=4$ & $\tau'=5$\\
\midrule
(157,192,4) & 141.9 & 216.8 & 289.0 & 361.2\\
(393,395,4) & 161.5 & 252.1 & 336.0 & 420.0\\
\bottomrule
\end{tabular}
\caption{Blockwise MaxMinors costs ($\log_2$) with $\tau'$ ciphertexts for the rows $\cF^\times$ and $\cF^+_{64}$ of \cref{tab:sk-params}. Beyond $\tau'=2$ the cost grows linearly with $\tau'$.}
\label{tab:sk-attacks}
\end{table}

\subsection{Public-key parameters for a 32-bit payload}

\Cref{tab:pk-params} gives the same information for the public-key scheme. For affine classes, several key syndromes pay off: with $k$ slots, the $L$ side of the decoder only needs $k(n-b)\ge D_\cF+k+131$, so that $n$ can be much smaller than $m$, down to the length required by security, and the element $u$ is shared by the $k$ slots. For four additions, $k=5$ slots, a single batch of four ciphertexts and $(m,n)=(227,46)$ give ciphertexts of 7.8~kB, $17\%$ less than the best set with $k=1$ (9.4~kB with $(m,n)=(193,195)$); for 16 and 64 additions the gain is $19\%$ and $5\%$ (17.4~kB and 81.2~kB with $k=1$). The key then relies on RSL with $kn$ syndromes, which is far from the bound $k\le w-1$ in these rows. For products, the best sets have $k=1$: the $L$ side is not amortized, since the factors $\Gamma_{i,j}$ depend on the messages of each slot, and the lengths are set by the security of the key rather than by correctness. Products remain much more expensive than additions: the quadratic term has dimension $\binom{w+1}{2}r^2$, or $\binom{w+1}{2}\binom{r+1}{2}$ inside a batch, which pushes $m$ above $500$.

\begin{table}[h]
\centering\scriptsize
\setlength{\tabcolsep}{2pt}
\begin{tabular}{@{}lcccccccccccc@{}}
\toprule
Class & $k$ & $\ell$ & $(w,r)$ & $D_\cF$ & $(m,n)$ & $(a,b)$ & bits & key & ct & RSL-M. & RSL-c. & kB (fresh / eval.)\\
\midrule
$\cF^{+}_{4,\ell}$ & 5 & 4 & (8,11) & 88 & (227,46) & (7,1) & 35 & 153.3 & 142.9 & 159.0 & 253 & 7.83 / 7.83\\
$\cF^{+}_{16,\ell}$ & 4 & 8 & (8,10) & 160 & (297,76) & (5,2) & 40 & 135.3 & 148.7 & 156.8 & 140 & 14.11 / 14.11\\
$\cF^{+}_{64,\ell}$ & 2 & 8 & (7,9) & 504 & (640,323) & (4,4) & 32 & 143.9 & 183.5 & 157.2 & 234 & 77.52 / 77.52\\
$\cF^\times_{\mathrm{same}}$ & 1 & 2 & (6,6) & 549 & (687,700) & (3,14) & 42 & 142.7 & 142.7 & 155.6 & 1038 & 120.2 / 180.3\\
$\cF^\times_{\mathrm{cross}}$ & 1 & 1 & (5,5) & 425 & (559,1034) & (1,47) & 47 & 128.0 & 128.0 & -- & -- & 144.5 / 216.8\\
$\cF^{\mathrm{ip}}_{4,\ell}$ & 1 & 4 & (5,7) & 805 & (939,1072) & (1,67) & 67 & 128.0 & 176.9 & 169.5 & 1176 & 251.7 / 377.5\\
\bottomrule
\end{tabular}
\caption{Smallest public-key parameter sets with a payload of at least 32 bits ($kab$ bits with $k$ slots), $q=2$, decryption failure below $2^{-128}$. Affine classes use polynomial subspaces and classes with products use subfields. ``key'' and ``ct'' are the CryptographicEstimators costs of the key instance $[2n,n]$ of weight $w$ and of the known-message ciphertext instance $[(k+2)n,n]$ of weight $r$ (Support-Minors for the key in the first two rows, MaxMinors otherwise); ``RSL-M.'' is the minimum of our RSL-Minors estimates (required to be at least $155$) on the $[(k+2)n,n]$ and $[2n,n]$ instances with $\ell n$ syndromes and on the key with $kn$ syndromes, and ``RSL-c.'' the minimum of the combinatorial RSL costs on the same instances. The public key has $(k+1)mn$ bits ($kmn$ bits plus a seed with a seeded $h$).}
\label{tab:pk-params}
\end{table}

\begin{remark}[Circuit privacy]\label{rem:params-privacy}
Circuit privacy is only considered for the public-key scheme (\cref{sec:privacy}). The public-key parameter sets of this section for the affine classes $\cF^+_{A,\ell}$ (\cref{tab:pk-params,tab:large}) give a circuit-private evaluation of the affine functions of $\lceil A/\ell\rceil$ batches as they are (\cref{thm:priv-affine}): padding the batches with zero coefficients by fresh encryptions of zero does not increase the noise dimension. They do not cover the circuit-private evaluation of the bilinear class $\cB_P$ of \cref{thm:priv-bilinear}, which modifies the encoding of the inputs (batches of $2P+2$ ciphertexts, hence $r\ge2P+3$) and the evaluation; we do not give parameters for this extension. In particular, the parameter sets for $\cF^\times_{\mathrm{same}}$, $\cF^\times_{\mathrm{cross}}$ and $\cF^{\mathrm{ip}}_{4,\ell}$ are for the plain evaluation of \cref{sec:pk}, which is not circuit-private.
\end{remark}

\subsection{Large payloads}\label{sec:params-large}

For a fixed class and a payload tending to infinity, the ranks can stay fixed: for fixed ranks, all the attack costs above increase with the length of the code. We fix $r=3$ in the secret-key setting and $r=5$, $w\in\{5,6,7\}$ in the public-key setting, and we optimize the shape. In the limit:
\begin{itemize}
\item \emph{Affine classes, polynomial subspaces.} The correctness rules allow $m=a+D_\cF+132$ and $n=b+D_\cF+132$ (secret key) or $n=b+\lceil(D_\cF+k+131)/k\rceil$ (public key, $k$ slots), whatever $a$ and $b$. The ratio of the payload to the fresh ciphertext tends to $1/2$ in the secret-key setting (to $1$ with a seeded $u$), and to $k/(k+1)$ with $k$ slots in the public-key setting, for every number of additions.
\item \emph{Classes with products, subfields.} $D_\cF$ is linear in $\rho=\min(a,b)$. Write $c_K=m/a$ and $c_L=n/b$; $\gcd(m,n)=1$ forbids them to be both even. For one product in the secret-key scheme, $D_\cF=r^2+2ar$ when $a\le b$, so $c_K\ge2r+2$; the best shape is $c_K=2r+3$ and $c_L=2$, with ratio $1/(4(2r+3))$; $2r$ is replaced by $2Pr$ for $\cF^{\mathrm{ip}}_P$. In the public-key scheme with $k$ slots and $a\ll b$, the joint rank of the factors over the slots stays at most $a$, the $L$ side is not amortized but $u$ is shared, and the ratio tends to $k/(2(k+1)c)$, where $c$ is the smallest odd integer at least $2wr+2$ for $\cF^\times_{\mathrm{cross}}$, $wr+2$ for $\cF^\times_{\mathrm{same}}$, and $2\lceil P/\ell\rceil wr+2$ for $\cF^{\mathrm{ip}}_{P,\ell}$; for $k=1$ these are the shapes of the secret-key case.
\end{itemize}
After a product, the evaluated ciphertext has three ring elements ($2k+1$ with $k$ slots). \Cref{tab:large} gives the limits and the best parameter sets that we found for a payload of $2^{20}$ bits. At this size the lengths of the affine sets are set by security rather than by the payload ($n\approx1000$ to $1500$), which explains why the ratios are still well below their limits; the best public-key sets have $k=2$ slots, or $k=4$ for the inner product.

\begin{table}[h]
\centering\scriptsize
\setlength{\tabcolsep}{2.5pt}
\begin{tabular}{@{}llccccc@{}}
\toprule
& Class & $\cM$ & limit & $(m,n)$, $(a,b)$ at $2^{20}$ bits & ratio & security\\
\midrule
SK, $r=3$ & $\cF^+_4$ & subsp. & $1/2$ & (1315,1041), (1171,897) & 0.384 & 137.7\\
& $\cF^+_{16}$ & subsp. & $1/2$ & (1351,1076), (1171,896) & 0.361 & 138.4\\
& $\cF^+_{64}$ & subsp. & $1/2$ & (1495,1221), (1171,897) & 0.288 & 141.1\\
& $\cF^\times$ & subf. & $1/36$ & (1467,12866), (163,6433) & 0.0278 & 198.2\\
& $\cF^{\mathrm{ip}}_4$ & subf. & $1/108$ & (4401,12866), (163,6433) & 0.0093 & 193.8\\
\midrule
PK, $r=5$ & $\cF^+_{4,1}$, $k=2$, $w=6$ & subsp. & $2/3$ & (849,1067), (597,940) & 0.413 & 128.1\\
& $\cF^+_{16,1}$, $k=2$, $w=6$ & subsp. & $2/3$ & (1209,1186), (597,879) & 0.244 & 129.7\\
& $\cF^+_{64,1}$, $k=2$, $w=6$ & subsp. & $2/3$ & (3223,1475), (1171,448) & 0.074 & 133.0\\
& $\cF^\times_{\mathrm{same}}$, $\ell=2$, $k=2$, $w=5$ & subf. & $1/81$ & (3451,8812), (119,4406) & 0.0115 & 153.0\\
& $\cF^\times_{\mathrm{cross}}$, $k=2$, $w=5$ & subf. & $1/159$ & (5073,11782), (89,5891) & 0.0058 & 158.2\\
& $\cF^{\mathrm{ip}}_{4,2}$, $k=4$, $w=5$ & subf. & $1/258$ & (5043,12788), (41,6394) & 0.0033 & 128.1\\
\midrule
\multicolumn{7}{@{}p{0.95\linewidth}@{}}{PK with $k=1$, $w=5$, same classes: ratios $0.332$, $0.216$, $0.069$, $0.0086$, $0.0045$, $0.0023$ at $2^{20}$ bits; limits $1/2$, $1/108$, $1/212$, $1/412$.}\\
\bottomrule
\end{tabular}
\caption{Ratio of the payload ($kab$ bits) to the fresh ciphertext ($2mn$ bits for the secret key, $(k+1)mn$ bits for the public key) for large payloads. The limit is for a payload tending to infinity with fixed ranks (\cref{sec:params-large}: $1/2$, $1/(4(2r+3))$ and $1/(4(2Pr+3))$ for the secret key, $k/(k+1)$ and $k/(2(k+1)c)$ for the public key); the last three columns give the best parameter set that we found for a payload of at least $2^{20}$ bits (128~kB) and its security, i.e.\ the minimum of the attacks of \cref{tab:sk-params} except shortening and truncating, or of \cref{tab:pk-params}, with the 27-bit margin subtracted from RSL-Minors. With $k=4$ slots the limits are higher ($0.8$ for affine classes, $0.0148$, $0.0075$ and $0.0039$ for products), but at $2^{20}$ bits the larger key rank $w$ required by the RSL attacks on the key makes $k=2$ better, except for the inner product.}
\label{tab:large}
\end{table}

\subsection{Comparison}

\Cref{tab:comparison} compares the schemes, on the smallest ciphertext evaluating one product with at least 32 bits of payload, and on the ratio of the payload to the ciphertext for a payload of $2^{20}$ bits. ADG decrypts deterministically, while our schemes fail with probability below $2^{-128}$.

\begin{table}[h]
\centering\footnotesize
\setlength{\tabcolsep}{2pt}
\begin{tabular}{@{}llccccc@{}}
\toprule
Scheme & Setting, assumption & PQ & Degree & Ct./key & Product, $\ge$32 bits & Large payloads\\
& & & & & fresh / eval. & affine / product\\
\midrule
ADG~\cite{ADG25} & SK, fixed-support RD & \checkmark & $O(1)$ & 9 & 0.9~kB$^\dagger$ & -- / --\\
This work & SK, $\DIBRD$ & \checkmark & $O(1)$ & unlimited & 7.5 / 11.3~kB & 0.38 / 0.028\\
This work & PK, $\DIRSL^{(1)}_2$, $\DIRSL_{k+2}$ & \checkmark & $O(1)$ & unlimited & 144.5 / 216.8~kB & 0.41 / 0.0058\\
CHKV~\cite{CHKV25} & SK, sparse LPN + DDH/DCR & $\times$ & $O(\frac{\log\lambda}{\log\log\lambda})$ & unlimited & -- & --\\
\bottomrule
\end{tabular}
\caption{Comparison at the 128-bit classical level. ``PQ'': post-quantum; CHKV relies on DDH or DCR and is therefore not directly comparable. Large payloads: ratio of the payload to the fresh ciphertext at $2^{20}$ bits, for four additions and for one product of independent ciphertexts (\cref{tab:large}); the limits are $1/2$ and $1/36$ for the secret-key scheme, and $k/(k+1)$ and $k/(2(k+1)(2wr+3))$ for the public-key scheme with $k$ slots. $^\dagger$Parameters of ADG for a payload of 20 bits only, allowing at most 9 ciphertexts per key; for a larger number of ciphertexts, the parameters of ADG grow with the number of independent ciphertexts. Large-payload ratios are not computed for ADG. Degree $O(1)$: any constant degree $d$, with parameters growing like $r^d$ for our secret-key scheme, $(wr)^d$ for our public-key scheme (\cref{rem:higher-degree,rem:pk-higher-degree}) and $w^d$ for ADG; our parameters are for degree two, and ADG gives parameters up to degree five. CHKV does not give concrete parameters.}
\label{tab:comparison}
\end{table}

\paragraph{ADG.} ADG has much smaller ciphertexts for its payload of 20 bits, but only for a very limited number of ciphertexts per key: its parameters allow nine ciphertexts, and grow with the number of independent ciphertexts. Our secret-key scheme removes the limit at the price of about $6$ to $8$~kB per ciphertext for 32 bits, and its payload grows with the parameters, up to almost the whole ciphertext for affine circuits.

\paragraph{CHKV.} The scheme of~\cite{CHKV25} reaches a degree $O(\log\lambda/\log\log\lambda)$ from sparse LPN, but relies on a second, linearly homomorphic scheme instantiated from DDH or DCR, and is therefore not post-quantum. Since our schemes are not compact, they cannot replace this layer (\cref{rem:compact}).

% ==================================================================
\section{Conclusion}
% ==================================================================

Reading the noise support from the ciphertext, instead of fixing it at key generation, takes rank-metric SHE out of the scope of the Brakerski barrier: decryption is nonlinear, the secret becomes uniform, and a key can protect an unlimited number of ciphertexts. The subspace decoder makes this possible without any pilot or reserved component, with a payload filling almost the whole ciphertext for affine circuits and a multiplicative packing with subfields, and the same decoder turns RQC into a public-key SHE whose multiple key syndromes and batches trade redundancy and noise for RSL assumptions. The symmetry group of a batch makes the evaluated ciphertexts of affine circuits and of bilinear circuits of two batches perfectly simulatable from their value, which gives circuit privacy without noise flooding. Open questions are a dedicated cryptanalysis of ideal blockwise decoding and ideal RSL with correlated shifts, adaptive correctness, circuit privacy against a receiver who sees the input ciphertexts and for degree-two circuits on three or more batches, and a compact code-based linearly homomorphic encryption with an unlimited number of ciphertexts per key, which could replace the DDH or DCR layer of CHKV.

% ==================================================================

\section*{Acknowledgment}
AI tools (Claude by Anthropic, and ChatGPT by OpenAI) were used during the preparation of this manuscript for drafting and language editing, \LaTeX{} assistance, exploratory discussions, and scripts used to compute the parameters. The authors take full responsibility
for all mathematical statements, proofs, and conclusions.


\begin{thebibliography}{99}\small

\bibitem{AAPS11} F.~Armknecht, D.~Augot, L.~Perret, A.-R.~Sadeghi. On constructing homomorphic encryption schemes from coding theory. IMACC 2011, LNCS 7089, 2011.

\bibitem{ABDGV24} N.~Aragon, P.~Briaud, V.~Dyseryn, P.~Gaborit, A.~Vinçotte. The Blockwise Rank Syndrome Learning problem and its applications to cryptography. PQCrypto 2024. IACR ePrint 2023/1875.

\bibitem{ADG25} C.~Aguilar Melchor, V.~Dyseryn, P.~Gaborit. Somewhat homomorphic encryption based on random codes. Designs, Codes and Cryptography 93(6):1645--1669, 2025.

\bibitem{AGHT18} N.~Aragon, P.~Gaborit, A.~Hauteville, J.-P.~Tillich. A new algorithm for solving the rank syndrome decoding problem. IEEE ISIT 2018.

\bibitem{BB21} M.~Bardet, P.~Briaud. An algebraic approach to the Rank Support Learning problem. PQCrypto 2021, LNCS 12841.

\bibitem{BdPMW16} F.~Bourse, R.~del Pino, M.~Minelli, H.~Wee. FHE circuit privacy almost for free. CRYPTO 2016. IACR ePrint 2016/381.

\bibitem{BBBG24} L.~Bidoux, P.~Briaud, M.~Bros, P.~Gaborit. RQC revisited and more cryptanalysis for rank-based cryptography. IEEE Trans.\ Inf.\ Theory 70(3):2271--2286, 2024.

\bibitem{BBBGNRT20} M.~Bardet, M.~Bros, D.~Cabarcas, P.~Gaborit, R.~Perlner, D.~Smith-Tone, J.-P.~Tillich, J.~Verbel. Improvements of algebraic attacks for solving the rank decoding and MinRank problems. ASIACRYPT 2020.

\bibitem{BBCGH18} S.~Bettaieb, L.~Bidoux, Y.~Connan, P.~Gaborit, A.~Hauteville. The Learning with Rank Errors problem and an application to symmetric authentication. IEEE ISIT 2018.

\bibitem{BELW26} S.~Bitzer, M.~Egger, M.~Liu, A.~Wachter-Zeh. Post-quantum secure aggregation via code-based homomorphic encryption. arXiv:2601.13031, 2026.

\bibitem{BGV12} Z.~Brakerski, C.~Gentry, V.~Vaikuntanathan. (Leveled) fully homomorphic encryption without bootstrapping. ITCS 2012.

\bibitem{BL11} A.~Bogdanov, C.~H.~Lee. Homomorphic encryption from codes. IACR ePrint 2011/622.

\bibitem{Bra12} Z.~Brakerski. Fully homomorphic encryption without modulus switching from classical GapSVP. CRYPTO 2012.

\bibitem{Bra13} Z.~Brakerski. When homomorphism becomes a liability. TCC 2013.

\bibitem{CHKV25} H.~Corrigan-Gibbs, A.~Henzinger, Y.~T.~Kalai, V.~Vaikuntanathan. Somewhat homomorphic encryption from linear homomorphism and sparse LPN. EUROCRYPT 2025. IACR ePrint 2024/1760.

\bibitem{CKKS17} J.~H.~Cheon, A.~Kim, M.~Kim, Y.~Song. Homomorphic encryption for arithmetic of approximate numbers. ASIACRYPT 2017.

\bibitem{DT18} T.~Debris-Alazard, J.-P.~Tillich. Two attacks on rank metric code-based schemes: RankSign and an IBE scheme. ASIACRYPT 2018.

\bibitem{EVZB24} A.~Esser, J.~Verbel, F.~Zweydinger, E.~Bellini. CryptographicEstimators: a software library for cryptographic hardness estimation. AsiaCCS 2024.

\bibitem{FV12} J.~Fan, F.~Vercauteren. Somewhat practical fully homomorphic encryption. IACR ePrint 2012/144.

\bibitem{Gen09} C.~Gentry. Fully homomorphic encryption using ideal lattices. STOC 2009.

\bibitem{Gen09thesis} C.~Gentry. A fully homomorphic encryption scheme. PhD thesis, Stanford University, 2009.

\bibitem{GHV10} C.~Gentry, S.~Halevi, V.~Vaikuntanathan. $i$-hop homomorphic encryption and rerandomizable Yao circuits. CRYPTO 2010, LNCS 6223. IACR ePrint 2010/145.

\bibitem{GHPT17} P.~Gaborit, A.~Hauteville, D.~H.~Phan, J.-P.~Tillich. Identity-based encryption from codes with rank metric. CRYPTO 2017.

\bibitem{HT15} A.~Hauteville, J.-P.~Tillich. New algorithms for decoding in the rank metric and an attack on the LRPC cryptosystem. IEEE ISIT 2015.

\bibitem{JPS13} C.-P.~Jeannerod, C.~Pernet, A.~Storjohann. Rank-profile revealing Gaussian elimination and the CUP matrix decomposition. Journal of Symbolic Computation 56:46--68, 2013.

\bibitem{OJ02} A.~V.~Ourivski, T.~Johansson. New technique for decoding codes in the rank metric and its cryptography applications. Problems of Information Transmission 38(3), 2002.

\bibitem{RQC18} C.~Aguilar Melchor, O.~Blazy, J.-C.~Deneuville, P.~Gaborit, G.~Zémor. Efficient encryption from random quasi-cyclic codes. IEEE Trans.\ Inf.\ Theory 64(5), 2018.

\end{thebibliography}
\end{document}